\documentclass[sigconf]{acmart}
\AtBeginDocument{%
  }

\setcopyright{none}
\copyrightyear{2027}
\acmYear{2027}
\acmDOI{}
\acmISBN{}
\acmConference[CHI '27]{CHI Conference on Human Factors in Computing
  Systems}{May 10--14, 2027}{Pittsburgh, PA, USA}
\acmBooktitle{CHI Conference on Human Factors in Computing Systems
  (CHI '27), May 10--14, 2027, Pittsburgh, PA, USA}
\makeatletter
\let\preprint@origpermission\footnotetextcopyrightpermission
\renewcommand\footnotetextcopyrightpermission[1]{%
  \preprint@origpermission{%
    Accepted to the 2027 CHI Conference on Human Factors in Computing
    Systems (CHI~'27), May 10--14, 2027, Pittsburgh, PA, USA. This is
    the authors' version of the work; the definitive Version of Record
    will be published in the ACM Digital Library.}}
\makeatother

\usepackage{booktabs}
\usepackage{tabularx}
\usepackage{array}
\usepackage{graphicx}
\usepackage{xcolor}
\newcommand{\rev}[1]{#1}
\usepackage[normalem]{ulem}

\newcolumntype{Y}{>{\raggedright\arraybackslash}X} 

\begin{document}

\title{When What to Model Is Unclear: Developing Social Simulations for Wicked Policy Problems}

\author{Yuxuan Li}
\affiliation{%
  \institution{School of Computer Science, Carnegie Mellon University}
  \city{Pittsburgh}
  \country{United States}
}
\email{yuxuanll@andrew.cmu.edu}

\author{Kyzyl Monteiro}
\affiliation{%
  \institution{School of Computer Science, Carnegie Mellon University}
  \city{Pittsburgh}
  \country{United States}
}
\email{kyzyl@cmu.edu}

\author{Sauvik Das}
\affiliation{%
  \institution{School of Computer Science, Carnegie Mellon University}
  \city{Pittsburgh}
  \country{United States}
}
\email{sauvik@cmu.edu}

\author{Hirokazu Shirado}
\affiliation{%
  \institution{School of Computer Science, Carnegie Mellon University}
  \city{Pittsburgh}
  \country{United States}
}
\email{shirado@cmu.edu}

\renewcommand{\shortauthors}{Li et al.}

\begin{abstract}
Social simulations can help policy practitioners reason about wicked problems involving rare, high-stakes situations difficult to observe directly.
Yet informing a concrete setting requires representing consequential context, which may not be fully known in advance.
We study how contextualized social simulations can be developed through a 28-month collaboration with emergency preparedness professionals.
Our analysis shows provisional simulations made assumptions and behaviors inspectable, helping practitioners identify consequential context and grounding needs; successive revisions exposed further dependencies.
We characterize \rev{this pattern of iterative development} as \emph{recursive modeling}.
Context expanded beyond agent characteristics to social relationships, physical conditions, institutional \rev{procedures}, and historical knowledge.
LLM agents supported this process by making emerging context easier to enact, while behavior under incomplete specifications increased grounding needs.
Our findings \rev{highlight how} recursive modeling \rev{can support the development of} contextualized social simulations when what \rev{should be} model\rev{ed} is not fully known in advance.

\end{abstract}


\begin{teaserfigure}
  \includegraphics[width=\textwidth]{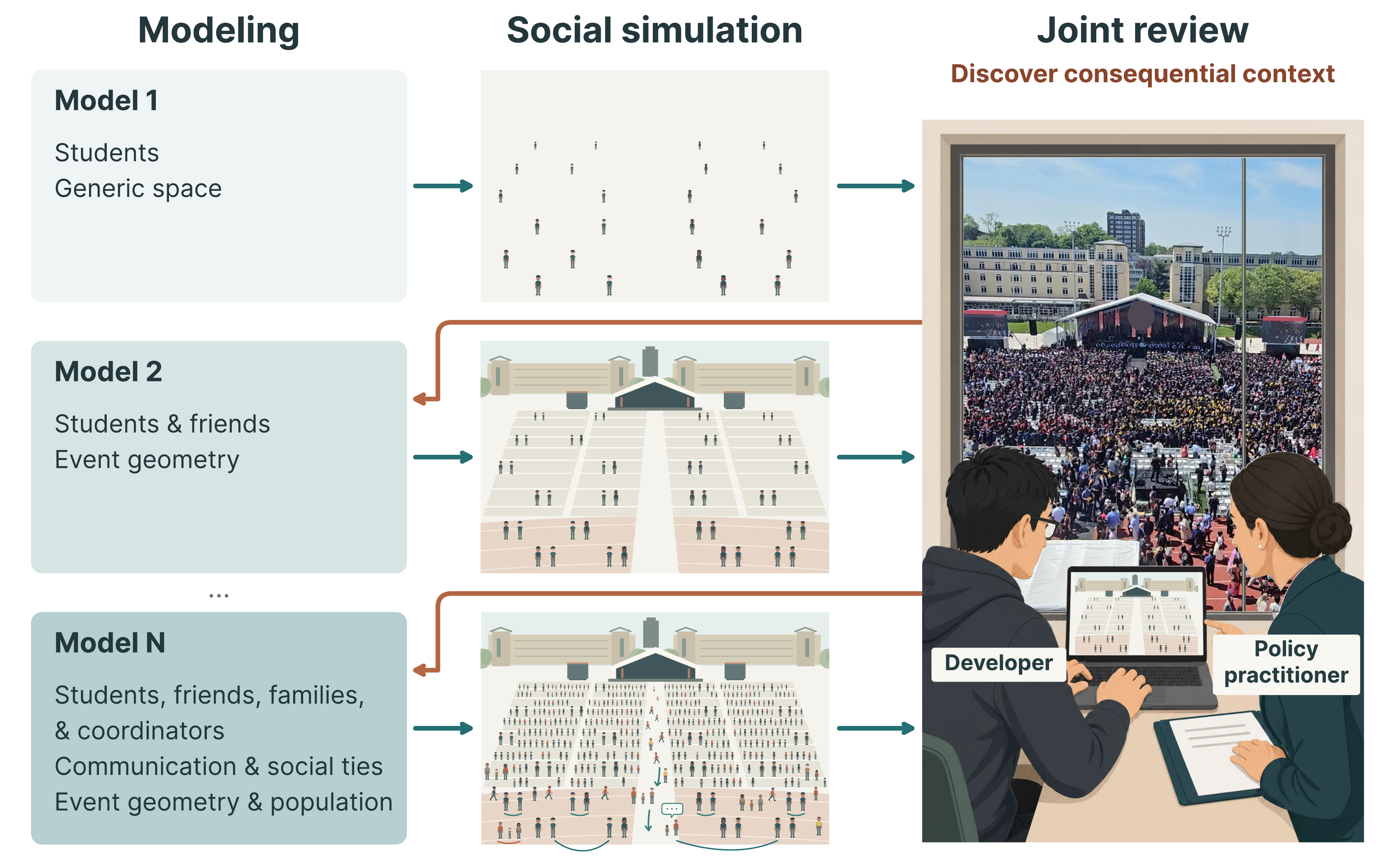}
    \caption{Recursive modeling \rev{in LLM-agent social simulation.}
    Social simulations can support policy practice when they represent context relevant to a particular decision, yet even practitioners may not know at the outset what needs to be represented.
    \rev{LLM agents support the generation of provisional behavior from incomplete contextual specifications, allowing practitioners to inspect simulation outputs and identify consequential omissions and dependencies.}
    \rev{Each revised specification changes the simulated behavior available for inspection and what contextual requirements may become relevant next.}
    }
  \Description{Conceptual overview of recursive modeling. The figure is organized into three columns: Modeling, Social simulation, and Joint review. On the left, successive models become more contextually specified, progressing from Model 1 with students in a generic space, to Model 2 with students, friends, and event geometry, and eventually Model N with students, friends, families, coordinators, communication and social ties, and a more detailed event geometry and population. The center shows the corresponding simulations becoming more situated and populated. On the right, a developer and policy practitioner jointly review the simulation while observing the real commencement setting. Forward arrows connect each model to its simulation and then to joint review, while return arrows show consequential context discovered through review feeding into the next model specification. The figure illustrates the state-dependent process underlying recursive modeling: each simulation version helps reveal what the following version needs to represent.}
  \label{fig:teaser}
\end{teaserfigure}


\maketitle

\section{Introduction}

\rev{Developing} effective safety policies for high-stakes events such as pandemics, security crises, and climate disasters is a ``wicked problem''~\cite{rittel1973dilemmas}---i.e., a problem that is difficult or impossible to optimally solve because of incomplete, contradictory, or changing requirements.
Under such uncertainty, policymakers must nevertheless make consequential decisions~\cite{marchau2019decision, walker2012deep, lempert2003shaping, lempert2002agent}.
This uncertainty is difficult to resolve through direct empirical study because the situations policymakers need to reason about may be rare, high-stakes, or ethically problematic to reproduce with real people.
Social simulation offers a way to support policy decision-making by generating and examining possible human responses and collective outcomes before those situations occur~\cite{macy2002factors, lempert2002agent, bruch2015agent, gilbert2018computational}.

To inform a particular policy decision, however, a social simulation must reflect the context in which that decision will be operationalized~\cite{kleijnen1995verification, rykiel1996testing, grimm2020odd}.
An evacuation model for a university commencement, for example, may need to account for who is present, how people are related, where they are seated, which routes they can use, and what information they receive.
Large language model (LLM) agents create new opportunities for building such contextualized social simulations. 
While conventional social simulations require behavioral assumptions to be computationally specified~\cite{bonabeau2002agent, macal2005tutorial, gilbert2005simulation}, LLM agents can condition behavior directly on natural-language descriptions of actors, relationships, situations, and goals~\cite{park2022social, park2023generative, ashkinaze2025plurals}. 
This flexibility makes rich social context easier to represent and revise without formally specifying the behavioral consequences of every contextual condition.

Yet this flexibility does not determine which aspects of the context are consequential for the model.
No simulation can represent every aspect of a real-world setting, and for wicked problems, even policymakers may not know in advance which aspects matter.
In the commencement example, chair layout may seem incidental until questions about movement, social relationships, or evacuation make them consequential.
Relevant knowledge may also be distributed across people, documents, routines, and past events.
Model specification must therefore proceed without a complete understanding of which contextual details will ultimately matter.
We therefore ask: \textbf{How can we develop social simulations for wicked problems in policy practice when we do not know what to model in advance?}

We study this question through a 28-month collaboration with university emergency preparedness professionals.
We began with interviews, process mapping, and discussions of past incidents, then used what we learned to build LLM-agent simulations of emergency communication and response.
Over time, the collaboration shifted to commencement emergency planning, and we developed the simulation from a small abstract model to one representing roughly 13,000 students, family members, and staff, grounded in the stadium layout, accessibility constraints, social relationships, coordinators, communication procedures, and several emergency scenarios.
We qualitatively analyze this co-development process to understand:
(1) why relevant context cannot be fully specified in advance; (2) how it becomes discoverable through simulation development; (3) what kinds of context become consequential; and (4) how LLM agents enable and shape this process.

We found that relevant context was often not missing because practitioners lacked knowledge of the setting.
Instead, its relevance to the model became apparent only when a particular simulation brought its consequences into view.
Family relationships, for example, \rev{had not come up as a modeling concern in four earlier sessions with these practitioners and} became salient once the simulation represented social evacuation behavior; representing families made their seating locations important; and modeling those locations exposed movement patterns that brought historical commencement behavior into the discussion.
Relevant knowledge was also distributed across professional roles, institutional artifacts, and prior experience. 
Because different sources became relevant at different points in development, no single person or initial elicitation \rev{provided} a complete specification in advance.

We characterize this \rev{pattern of iterative development} as \emph{recursive modeling}: provisional simulations make assumptions and behaviors concrete enough to reveal consequential omissions and dependencies, while each revised specification changes what can become visible as relevant next (Fig. \ref{fig:teaser}).
The recursion lies in this relationship between execution and specification: the model being developed helps determine what the next model needs to represent.
Through this process, the simulation came to incorporate context relevant to practitioners’ policy decisions, including social relationships, physical conditions, institutional processes, and experiential knowledge.
LLM agents supported recursive modeling by allowing newly identified contextual conditions to be incorporated through natural-language representations.
Physical and operational constraints still required explicit representation, while the agents' ability to generate coherent behavior under incomplete specifications made continued grounding especially important.

This paper makes three contributions.
First, we provide a longitudinal account of developing a social simulation with emergency preparedness professionals, showing how \rev{practitioners used evolving simulations to examine preparedness challenges and inform their planning practices}.
Second, \rev{building on participatory modeling~\cite{colella1998participatory} and group model building~\cite{vennix1999group, koh2018designing, bolt2021analytical}, we characterize the recursive relationship between simulation execution and contextual specification.} 
Third, we identify the role and limits of LLM agents in this process\rev{:} natural-language behavioral representations support contextual revision while generative behavior under incomplete models increases the need for grounding.
Together, these contributions show how simulation can become a means of learning what the underlying model itself needs to represent \rev{and helping practitioners explore policy problems.}
\rev{These findings inform how social simulations can be developed} when consequential context is not fully known in advance, while progressively grounding them in what matters for the policy decisions they are intended to support.
\section{Related Work}

\subsection{Contextualizing Social Simulations}

Social simulation requires decisions about what parts of a social world to represent.
In agent-based modeling (ABM), researchers specify agents, behavioral mechanisms, interactions, and environments, then examine the collective patterns that follow~\cite{schelling1971dynamic, an2012modeling, macal2005tutorial}.
These models require assumptions about behavior and context to be represented computationally through rules, parameters, equations, or other formal mechanisms~\cite{macy2002factors, joo2013agent, rozo2019modelling, chen2008agent, helbing1995social}.
Such a priori specification becomes challenging when behavior depends on interpretation, relationships, and circumstances whose consequences are difficult to formalize in advance.
ABMs can represent such factors, but doing so requires modelers to decide which mechanisms matter and how to formalize them; results can also be sensitive to these modeling choices~\cite{sun2016simple, deangelis2019decision,aguirre2011contributions, groeneveld2017theoretical, ligmann2014using, cheng2018human}.

LLM agents provide a different way to represent context.
An agent can be conditioned on natural-language descriptions of a person, their relationships, what they know, and the situation they are in, allowing behavior to vary without requiring modelers to specify a separate behavioral rule for every condition~\cite{gao2024large, gurcan2024llm, sumers2023cognitive}.
Multi-agent simulations have used this flexibility to model social interaction and collective behavior: agents form relationships, coordinate activities, exchange information, and respond differently to changing scenarios~\cite{park2023generative, park2024generative, du2023multiagent, li2026systematic}.
Recent work has applied LLM-agent simulation to settings such as misinformation, epidemic response, environmental decision-making, and policy experimentation~\cite{hou2025can, hwang2025human, li2024agent, karten2025llm, li2024large, li2026whatif, li2026well}.
Surveys of this growing area likewise organize systems around how agents are profiled, how environments and scenarios are constructed, how agents interact, and how their behavior is evaluated~\cite{gao2024large, mou2026individual}.

Natural-language conditioning makes many social and semantic conditions easier to represent, but the broader simulated world still has to be specified.
LLM agents still require representations of their environment, available information and actions, and the physical or institutional constraints that shape behavior~\cite{sumers2023cognitive}.
Existing work commonly supplies this context through researcher-defined personas, datasets, prompts, scenarios, or environment descriptions~\cite{lukin2016personabank, liu2026cobra, li2026matraix}.
Much less attention has gone to how modelers determine which setting-specific details should enter those representations in the first place.
This is not simply a matter of selecting from a fixed inventory of contextual variables: the relevance of a condition may depend on how other parts of the setting are represented.

This issue is especially important for LLM agents because they can continue producing fluent, plausible behavior when consequential aspects of the setting are absent.
Recent critiques of generative social simulation raise related concerns about behavioral validity, stereotypes, and unwarranted confidence in simulated populations~\cite{agnew2024illusion, kapania2025simulacrum, zhou2024real, 10.1145/3715275.3732212}.
These concerns leave an unresolved development question: how can modelers determine what a contextualized social simulation needs to represent when relevant context cannot be fully known in advance?

\subsection{Participatory Modeling, Design, and Context Discovery}

Participatory modeling has a long history of involving stakeholders in deciding how complex systems should be represented.
Approaches such as participatory modeling and group model building bring stakeholders into problem formulation and model construction so that computational or conceptual models can draw on domain knowledge held by people who understand or are affected by the system~\cite{VOINOV2018232, vennix1999group, colella1998participatory, quimby2023participatory}.
These approaches use the modeling process to make assumptions explicit, compare different understandings of a problem, and construct shared representations.
\rev{Group model building, developed largely within system dynamics, uses facilitated workshops in which a client group helps define a problem, set the model boundary, and map its causal structure~\cite{vennix1999group}. Koh et al. adapted these workshops to agent-based modeling, with stakeholders identifying agents, variables, and interactions and later reviewing a near-final model~\cite{koh2018designing}. Bolt et al. describe how a model can take on different roles as such a project unfolds, from a shared object for communication to a tool for experimentation~\cite{bolt2021analytical}.}
Building a model can therefore be a learning process in which participants and modelers refine their understanding of the system being represented.
\rev{These traditions already treat complexity, interdependence, and iterative learning as central to modeling, and the collaboration we report follows this participatory and iterative approach.}

In HCI, participatory design approaches a related problem from a different tradition.
Participatory design has long challenged the assumption that users can provide complete requirements before design begins~\cite{schuler1993participatory, sanders2008co}.
Instead, cooperative prototyping treats users and designers as learning together through concrete representations of possible technologies and future practices; breakdowns and shifts in focus can reveal aspects of work that descriptions alone do not capture~\cite{bodker1991cooperative}.
Similarly, prototypes can be generative rather than merely evaluative, helping designers determine what deserves further attention~\cite{lim2008anatomy}.
Technology probes make this learning role especially explicit by using provisional deployments to learn about a setting and provoke new design possibilities~\cite{hutchinson2003technology}.
Research through Design similarly treats making and reflection on artifacts as a way of producing knowledge through design practice~\cite{10.1145/1240624.1240704}.
Across these traditions, engagement with an artifact can surface knowledge that is difficult to articulate in advance.

Participatory approaches extend these ideas to AI systems whose behavior may itself be difficult to anticipate.
Prior work has involved stakeholders in identifying values, fairness concerns, and requirements for algorithmic systems \cite{holstein2019improving, deng2025weaudit}, while other work develops representations and design methods that help domain experts reason about unfamiliar AI capabilities \cite{lindley2020researching, ma2020domain, Dolata2024DevelopmentITA}.
Iteration in these settings can revise both the system and stakeholders' understanding of the problem.
Most of this work, however, concerns requirements, values, practices, or design possibilities around an AI system.
LLM-agent social simulation introduces an additional modeling question: stakeholders must also determine what aspects of a social world the simulation should represent.

Our work sits at the intersection of these traditions.
From participatory modeling, we draw on the idea that constructing a representation of a complex system can itself support learning about that system.
From participatory design and prototyping, we draw on the idea that provisional artifacts can surface knowledge that is difficult to elicit beforehand.
Contextualized social simulation brings these two dynamics together because the artifact under development is also an executable representation of a social world. 
Practitioners can therefore engage not only with the artifact itself, but also with the behavior produced by a partial representation of that world. 
Such engagement may reveal contextual conditions that need to enter the model and, once incorporated, change what can become visible in subsequent simulations.
\rev{Because LLM agents can generate behavior from natural-language descriptions, much of the specification effort shifts from formalizing behavioral mechanisms to identifying and grounding the context on which that behavior depends.} 
We therefore examine how practitioners and developers can use provisional social simulations to discover contextual requirements that cannot be fully determined in advance.
\section{Methods}
\label{sec:methods}

We conducted a 28-month longitudinal collaboration with university emergency preparedness professionals to develop LLM-agent social simulations for decision support.
This section introduces emergency preparedness as the policy domain, describes our co-development method with the professional team, and explains our data collection and qualitative analysis. 

\subsection{Policy Domain}
\label{subsec:policy_domain}

Emergency preparedness concerns how organizations prepare for events whose occurrence, form, and consequences are uncertain and may threaten the safety of that organization's members~\cite{lempert2002agent, moss2002policy}.
These events range from severe weather and infrastructure failures to protests, bomb threats, and active-shooter incidents.
Direct experimentation is rarely possible, observational data are sparse for many high-consequence events, and lessons from one incident may depend heavily on the circumstances in which it occurred~\cite{palen2010vision, comfort2007crisis, helbing2005self, helbing2006disasters}.
Emergency preparedness therefore requires consequential decisions under substantial uncertainty.

Many of these decisions concern how established safety policies are carried out in a particular setting.
Emergency planners decide where personnel should be positioned, which routes should be used, how accessible evacuation should be organized, what information should be communicated, and how plans should change across hazards.
The consequences of these choices depend on local conditions, including the people present, the physical environment, available resources, organizational responsibilities, and how people respond to information.
Human behavior during emergencies is also shaped by social relationships and communication~\cite{nilsson2009social, van2021evacuation, templeton2024agent}, while digital communication introduces information from official channels, social media, and other sources~\cite{starbird2014rumors, takayasu2015rumor, reuter2018fifteen}. The multiplicative and contingent dependencies of these, and other, variables makes it nigh impossible for emergency planners to create globally optimal solutions, as is characteristic of ``wicked problems'' more generally \cite{rittel1973dilemmas}.  

Emergency preparedness is therefore a useful domain for studying contextualized social simulation: policy decisions depend on social, physical, informational, and institutional conditions, while the relevance of those conditions can change across scenarios. 

\subsection{Longitudinal Co-development Engagement}
\label{subsec:co_development}

This paper reports on our partnership with the emergency preparedness and crisis communication functions of a large U.S. university from May 2024 to August 2026.
\rev{The first months were spent establishing contact and setting up the collaboration through two unrecorded meetings, and the first recorded session took place in September 2024.}
Our core participants were five professionals whose responsibilities covered emergency planning, business continuity, crisis communication, social-media monitoring, and operational response: a Senior Director for Disaster Recovery and Business Continuity Services (\textit{P1}), a Senior Director for Reputation and Issues Management (\textit{P2}), a Director for Social Media (\textit{P3}), and two Emergency Preparedness and Response Specialists (\textit{P4}, \textit{P5}).
Their work also involved university police, student affairs, facilities, communications, event organizers, and other units as relevant to particular scenarios.

\begin{figure*}
    \centering
    \includegraphics[width=\textwidth]{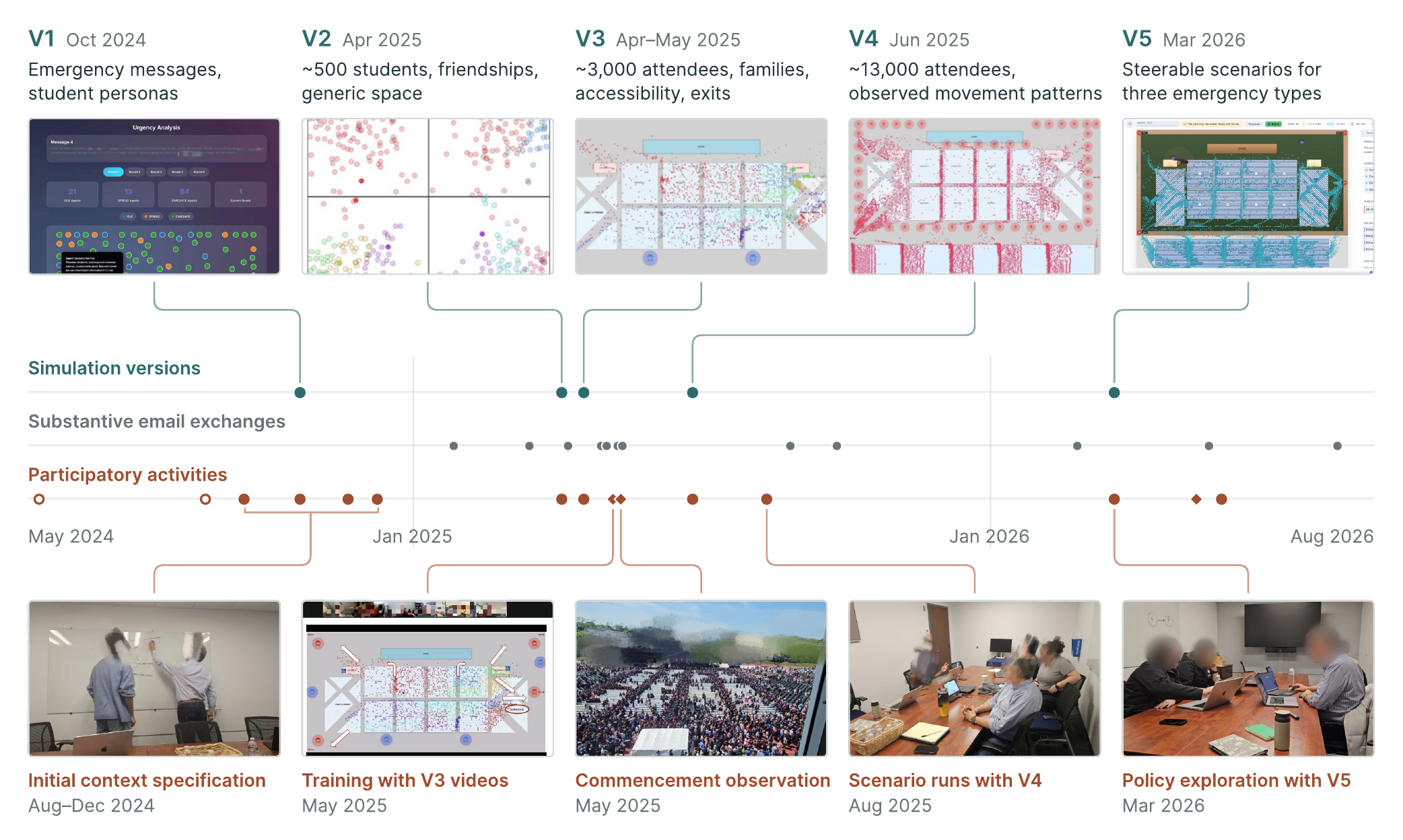}
    \caption{\rev{Timeline of the 28-month engagement. The top row shows the five simulation versions and the bottom row shows the corresponding participatory activities, each linked to its date in the chart between them. Among the participatory activities, filled circles indicate recorded meetings, open circles indicate unrecorded meetings, and diamonds indicate coordinator training and the two commencement observations. Analysis followed the end of data collection in August 2026.}}
    \Description{Timeline figure spanning May 2024 to August 2026. A top row of five screenshots shows simulation versions V1 to V5, each labeled with its date and a short description. A middle chart has three labeled rows on a shared time axis, for simulation versions, substantive email exchanges, and participatory activities. Lines connect each version to its date in the first row. Email exchanges are spread from January 2025 to August 2026. In the participatory activities row, two open circles in May and August 2024 mark unrecorded meetings, ten filled circles mark recorded meetings clustered in late 2024 and spring 2025 with further meetings in 2026, and diamonds mark coordinator training and the commencement observations in May 2025 and May 2026. A bottom row of five photographs shows initial context specification from August to December 2024, coordinator training with V3 videos in May 2025, the commencement observation in May 2025, scenario runs with V4 in August 2025, and policy exploration with V5 in March 2026, each connected by a line to its date in the chart.}
    \label{fig:timeline}
\end{figure*}

We use the term \emph{co-development} to describe the working arrangement through which the research team developed the simulations with sustained input from these professionals.
Researchers designed and implemented the simulation artifacts, while participants contributed situated knowledge by explaining their practices, sharing institutional materials, examining prototypes and simulation outputs, questioning assumptions, and proposing scenarios or revisions.
The study combined semi-structured interviews, recurring working sessions, email exchanges, review of preparedness materials, and in situ observation.
\rev{Across the engagement, we held ten recorded sessions with participants, comprising three formative interviews in late 2024, six working sessions in which participants reviewed a simulation version, and one follow-up interview in May 2026 (Fig.~\ref{fig:timeline}). Substantive email exchanges continued between sessions while researchers prepared revised artifacts. Engagement varied in intensity over the 28 months, reflecting the preparedness team’s broader responsibilities and the intermittent nature of commencement planning.}
This sustained engagement provided repeated opportunities to revise the simulations in response to participants' feedback and domain knowledge.

The five professionals were our sustained co-development partners.
Knowledge about other organizational units and about students, families, volunteers, and other people represented in the simulations entered primarily through these participants, institutional materials, and event observation rather than through equivalent longitudinal participation by those groups.
The contextual specification developed through the study therefore most directly reflects the knowledge, concerns, and practices accessible to this professional team.
The chronology and substance of the co-development are presented in Section~\ref{sec:codevelopment_process}.

\subsection{Data Collection and Analysis}
\label{subsec:data_analysis}

Across the 28-month case study, our qualitative corpus included recordings and transcripts from 10 interviews and working sessions (15 hours total), 12 email threads containing substantive discussion of model assumptions, contextual details, requested revisions, and follow-up questions, and field notes from meetings, post-session reflections, and commencement observations.
Interviews focused on participants' practices and experiences, while working sessions centered on reviewing simulation versions, discussing their behavior, and identifying changes to subsequent versions.
The recorded sessions, substantive email exchanges, and field notes formed the primary interactional record for our thematic analysis.
\rev{Apart from the two early meetings that set up the collaboration, every meeting with participants was recorded, and Appendix~\ref{app:record} lists all recorded sessions and email exchanges.}

We also maintained records of simulation versions and scenario discussions and collected institutional materials throughout the collaboration.
These included event layouts, emergency plans, communication scripts, materials documenting prior incidents and preparedness practice, and process and stakeholder maps.
Some maps and materials were supplied directly by participants; others were created by the research team from earlier interviews and working sessions and then reviewed, corrected, or extended by participants.
We used these artifacts alongside the interactional record to reconstruct what information was available at different points in the study and to trace when particular contextual conditions entered or changed the simulation, rather than treating every artifact as a unit of thematic coding.
In May 2025 and May 2026, we observed the university's annual commencements from the event's emergency operations area\rev{. In 2025, we also video-recorded the event from a media room above the bleachers, capturing most of the stadium from arrival to departure}.
These observations also generated field notes about the event setting, movement patterns, and planning activities visible from the operations area.
All procedures involving participants were reviewed and approved by the university's Institutional Review Board.

These sources played different roles in the development of the simulation.
Direct observation of commencement provided evidence about routine movement, including path use, congregation, exit choice, and dispersal time.
Institutional materials informed representations of the physical setting, communication procedures, and organizational roles, while professional experience and records of prior incidents informed expectations about behavior and emergency response.
Some emergency scenarios necessarily remained exploratory because we did not observe a real bomb threat, active-shooter incident, or emergency evacuation during the study.
We therefore use \emph{grounding} to refer to connecting particular parts of the simulation to available evidence, rather than treating the simulation as having been validated as a whole against rare-event behavior.
\rev{Within this scope, the 2025 observation and practitioners' recognition of the revised movement provide qualitative grounding for routine, non-emergency movement, and practitioners' accounts and the use of simulation outputs in training and planning show that the simulation was useful for preparedness discussion. Predictive validation of routine or emergency behavior lies outside the scope of this study.}

\rev{We conducted the analysis after data collection ended in August 2026. The first author, who developed the simulations and took part in every session,} conducted open coding across the corpus, using codes that stayed close to what occurred in each episode, such as introducing an unmodeled condition, questioning a simulation assumption, explaining expected behavior, or comparing an output with prior experience~\cite{strauss1987qualitative}.
\rev{This role gave the first author close familiarity with each episode and also risked reading the record through a developer's expectations. Two other researchers therefore reviewed coded excerpts against the source transcripts and emails, questioned how codes were defined and applied, and discussed emerging interpretations with the first author as the codebook developed. Disagreements were resolved through discussion until consensus was reached.}
We used these codes as the basis for a thematic analysis across the longitudinal corpus~\cite{braun2006using}, tracing when contextual details appeared, what prompted their relevance to become apparent, and how they figured in later discussions and simulation versions.
For the analysis presented in this paper, we subsequently organized these patterns around four questions that emerged as central to understanding the co-development process: why relevant context could not be fully specified in advance, how it became discoverable through simulation development, what kinds of context became consequential, and how LLM agents shaped this development process.
We checked the resulting themes against the full chronology and retained cases that complicated emerging interpretations.
\rev{Recursive modeling emerged during this synthesis as a higher-level interpretation of recurring sequences across simulation versions.}
The final codebook is provided in Appendix~\ref{app:codebook}.

\section{Simulation Development Process}
\label{sec:codevelopment_process}

The simulation changed substantially over the course of our collaboration.
Table~\ref{tab:iterations} summarizes five major versions, each of which incorporated insights from earlier discussions and gave the preparedness team a different representation to examine.
In this section, we organize this development into three broader phases: the initial system, the iterative development of the commencement simulation, and the final system used for scenario exploration.
Technical details of the implementations are provided in Appendix~\ref{app:simulation-implementation}.

\begin{table*}[t]
\centering
\small
\caption{Five major versions through the co-development process. The table summarizes the chronological progression, while the section text focuses on key turning points. Interfaces from Versions 2 and 5 are shown in Fig.~\ref{fig:simulations}. }
\begin{tabularx}{\textwidth}{
    >{\raggedright\arraybackslash}p{0.10\textwidth}
    >{\raggedright\arraybackslash}X
    >{\raggedright\arraybackslash}X
    >{\raggedright\arraybackslash}X
}
\toprule
&
\textbf{What the current simulation represented} &
\textbf{What became consequential through review} &
\textbf{What changed in the next specification} \\
\midrule

\textbf{V1} \newline Oct. 2024 &
Emergency messages, student personas, and social interaction &
Attention to messages, cultural and experiential differences, social-network visibility, and difficulty grounding simulated online behavior &
A bounded emergency-planning setting whose routine behavior could be observed \\
\addlinespace

\textbf{V2} \newline Apr. 2025 &
$\sim$500 students, friendship groups, a coarse commencement layout, and an evacuation message &
Accessibility, family relationships, actual announcements, emotional response, \rev{event scale}, coordinators, and evacuation time &
A larger simulation with more of the event's social and physical structure \\
\addlinespace

\textbf{V3} \newline Apr.--May 2025 &
$\sim$3,000 students, family ties, accessibility, seating constraints, exits, and coordinators &
Family seating geometry, exit characteristics, bleachers, coordinator placement, uneven exit use, and disagreement about expected movement &
Observation of the actual commencement and a grounded movement baseline \\
\addlinespace

\textbf{V4} \newline Jun. 2025 &
$\sim$13,000 attendees with movement grounded in the observed commencement &
Threat location, directional information, communication modalities, accessibility under different threats, and institutional response roles &
More specific emergency scenarios and interventions \\
\addlinespace

\textbf{V5} \newline \rev{Mar. 2026} &
A large-scale simulation that participants could steer and compare across emergency scenarios &
Historical evidence, police and organizational actions, workflow constraints, and further planning questions &
Continued preparedness work, follow-up interviews, and observation of the 2026 commencement \\
\bottomrule
\end{tabularx}

\label{tab:iterations}
\end{table*}

\begin{figure*}
    \centering
    \includegraphics[width=1.0\textwidth]{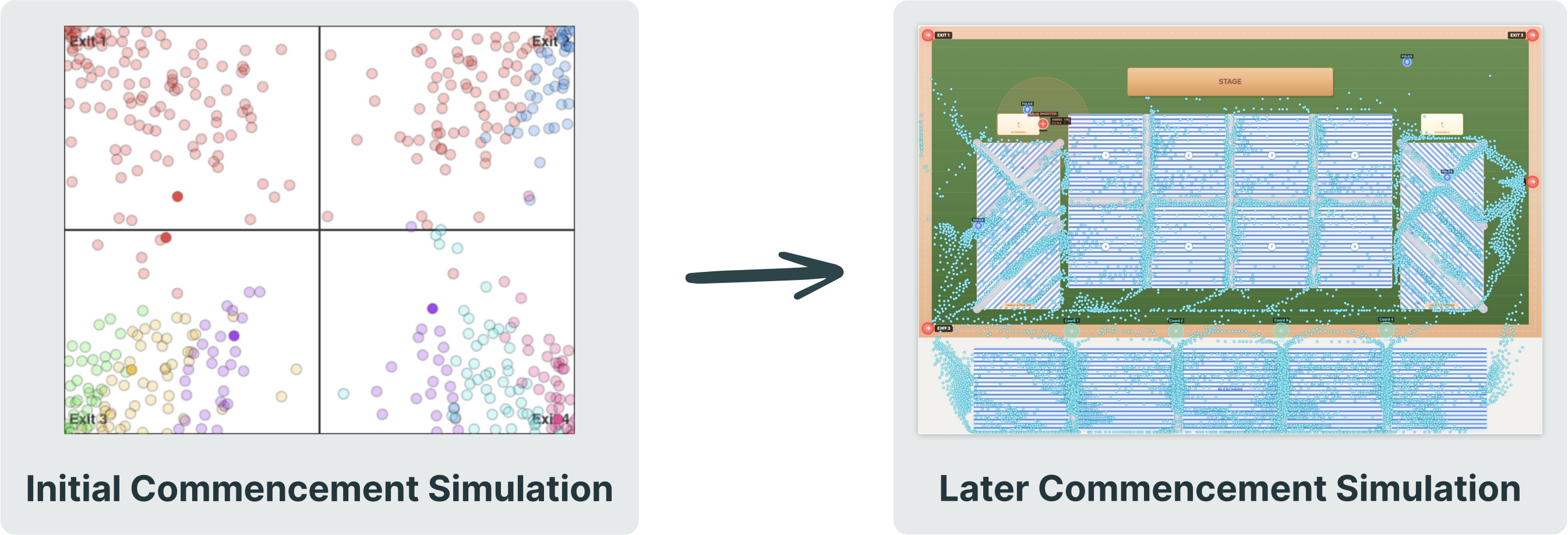}
    \caption{Evolution of the commencement simulation. The initial model (V2 in Table \ref{tab:iterations}) placed a small population in a simplified four-region space, while the later simulation (V5) represented roughly 13,000 students and family attendees within the stadium geometry and incorporated accessibility constraints, social relationships, coordinator roles, and other contextual conditions identified through successive rounds of review. \rev{In the left panel, colors indicate students' majors.}}
    \Description{Side-by-side comparison of the initial and final commencement simulations. The left panel shows the early simulation as a simplified rectangular space divided into four regions with four exits and a relatively small number of agents colored by major. The right panel shows the later large-scale simulation with a detailed stadium layout, dense attendee population, seating sections, paths, exits, coordinators, and other event-specific structure. An arrow between the panels indicates the development from the initial abstract representation to the substantially more contextualized final simulation.}
    \label{fig:simulations}
\end{figure*}

\subsection{Initial Simulation}
\label{subsec:initial_simulation}

Our first simulation modeled \rev{how students might interpret official emergency messages and how those interpretations, including misreadings, could spread among them}, grounded on interviews we had with participants about emergency messaging, misinformation, and social-media monitoring.
We represented students with different personas, exposed them to official messages, and examined how they interpreted and shared information.
Reviewing concrete agent responses prompted participants to raise assumptions that had received little attention during the interviews.
For example, our agents processed the full text of an alert, while one communications professional \rev{(\textit{P3})} pointed out a basic feature of actual message reception: ``People don't read. They just scan.''

Participants also questioned how capitalization would affect attention, how prior emergency experience or cultural background could shape interpretation, and how much of the social interaction relevant to an incident would ever be visible to the university.
These conversations gave us additional ways to contextualize the simulated students and exposed a practical difficulty for further development.
Much of the online behavior that interested the team occurred through private, ephemeral, or inaccessible channels, leaving little observable behavior against which we could ground the simulation.

Through these early reviews, we and the preparedness team converged on the university's annual commencement as a setting that was both relevant to their work and feasible to ground.
It preserved many of the concerns from the earlier simulation, including communication, social relationships, and emergency response, while providing a bounded population, an established venue and emergency plan, and a recurring event whose routine behavior we could observe directly. This made it possible to compare simulated behavior with ordinary real-world behavior before exploring emergency scenarios.

The first commencement simulation represented approximately 500 students in a generic rectangular area (the left panel of Fig.~\ref{fig:simulations}).
Students had friendship relationships, received an evacuation announcement, and chose where to move.
Once participants saw these relationships and movements represented together, they began identifying additional aspects of the event that could affect evacuation.
During the review, an emergency preparedness specialist \rev{(\textit{P5})} asked:

\begin{quote}
``Did you think about people with disabilities and they might want to exit through the one that has the ramp?''
\end{quote}

\rev{V2 had treated every student as moving in the same way, and seeing these uniform movements prompted the question. Neither accessibility nor family relationships had come up as a modeling concern in the four earlier sessions, although both were familiar features of every commencement.}
The same session brought up the university's actual evacuation announcement, students beginning the ceremony seated, family members located elsewhere in the stadium, differences in emotional response, event coordinators, crowd scale, and evacuation time.
These additions shaped the next simulation by expanding what the model needed to represent about the event.

\subsection{Iterative Development}
\label{subsec:iterative_development}

We next expanded the simulation to roughly 3,000 students and incorporated family relationships, accessibility needs, more of the stadium layout, event coordinators, and the university's evacuation message.
Representing families made their locations in the stadium relevant, which led participants to explain that family seating contained rows of chairs and additional paths.
The more detailed layout also brought differences among exits into the discussion, including their width and accessibility, and raised the question of how attendees in the bleachers would move through the venue.
As these physical conditions changed simulated crowd movement, participants began reasoning about where coordinators could intervene.
Looking at one run, \rev{\textit{P5}} observed:
\begin{quote}
``By the time some of these folks get to those volunteers, it's already too late because they're already bumping into each other.''
\end{quote}
This led to a discussion of moving coordinators closer to the seating sections, increasing their number, distinguishing volunteer roles, and using guidance to redistribute attendees across unevenly used exits.
The team also began considering simulation videos for coordinator training, making the credibility of represented movement more consequential.

As the physical representation became more detailed, practitioners noticed an implausible pattern: simulated attendees frequently moved through seating areas, whereas they expected people to rely primarily on stadium tracks and established pathways based on previous commencements.
The discrepancy made the team hesitant to use the full simulation video for training because it could give coordinators a misleading picture of where crowds would move\rev{, so the 2025 coordinator training drew only on selected clips and annotated screenshots (Section~\ref{subsec:final_simulation})}.
This disagreement identified routine crowd movement as an aspect of the model that required stronger empirical grounding.

We therefore joined the preparedness team during the 2025 commencement and recorded \rev{the event from the time attendees arrived until they had left the stadium}.
We observed track use, congregation, exit choice, family regrouping, and dispersal time\rev{. We then reviewed the footage with participants alongside the simulation and used the mismatches they identified} to revise routine movement in a simulation scaled to roughly the actual event population (the right panel of Fig. \ref{fig:simulations}).
During review of the resulting version, \rev{\textit{P1}} recognized the simulated use of the paths and lower stadium area:
\begin{quote}
``This is very much what we saw actually at the end of the ceremony.''
\end{quote}

Participants also identified remaining differences, including exits that were rarely used during ordinary departure and historical changes such as buses that had altered movement in previous years.
The 2025 observation therefore grounded specific aspects of routine, non-emergency movement while also revealing additional conditions relevant to subsequent versions.
Emergency scenarios continued to draw on institutional procedures, professional experience, prior incidents, and other historical evidence.

With the revised movement baseline, the team began examining more specific emergency scenarios.
\rev{These scenarios came from the team's own planning priorities. Participants saw severe weather as the most likely and most concerning emergency for the outdoor event, and their plans also covered targeted threats such as bomb threats and active shooters. For severe weather, we modeled an approaching tornado, for which the team's procedure was to move attendees out of the open stadium into nearby buildings.}
\rev{The tornado scenario} largely allowed attendees to use the planned evacuation routes, while a localized bomb threat made the location of the threat and the closure of particular exits important.
This in turn raised questions about whether an accessible route would remain usable, what information attendees would receive through spoken announcements and stadium displays, and how responsibilities would change once police assumed incident command.
\rev{The scenarios also differed in how attendees would learn of the hazard and what they would try to do, from seeing a storm approach and seeking shelter, to learning of a bomb threat through announcements, to hearing gunfire and fleeing or hiding. The simulation represented each hazard through its location, the exits it closed, and the announcements and coordinator instructions that reached agents. It did not model sensory cues such as a visible storm or the sound of gunfire, so agents learned of a hazard through institutional messages or their proximity to a represented threat.}
By this stage, exploring a single emergency scenario depended on combinations of social, physical, and organizational conditions that had entered the simulation through earlier rounds of development.

\subsection{Scenario Exploration and Practice Integration}
\label{subsec:final_simulation}

In the final phase covered by this study, we made previously identified contextual conditions easier to vary during scenario exploration.
Participants could vary announcements, coordinator locations, available exits, obstacles, and threat locations, then inspect the resulting crowd behavior and individual agent decisions and compare alternative runs.
The system retained the large commencement population and contextual representation developed through the earlier work.
Further implementation details are provided in Appendix~\ref{app:implementation-v5}.

Using the system to explore \rev{tornado}, bomb-threat, and active-shooter scenarios brought additional parts of emergency practice into the discussion.
Participants considered police response and incident command, the safety of coordinators, shelter-in-place procedures, backup communication resources, and how prior incidents should inform the assumptions used in a scenario.
For high-stakes cases, they wanted the simulation to draw more heavily on after-action reports and other historical evidence.
These scenario runs gave the team concrete situations in which to examine assumptions and identify planning questions, especially for emergencies that could not be observed directly during the study.

Participants also considered where simulation fit into the team's existing workflow.
Tabletop exercises are typically short and bring together specialists from several departments, so introducing a new simulation system during the exercise could take time away from the scenario discussion.
One preparedness specialist \rev{(\textit{P5})} instead described its role this way:
``I think the tool is really good for the prep work that helps support some of the tabletop.''

\begin{figure*}
    \centering
    \includegraphics[width=0.9\textwidth]{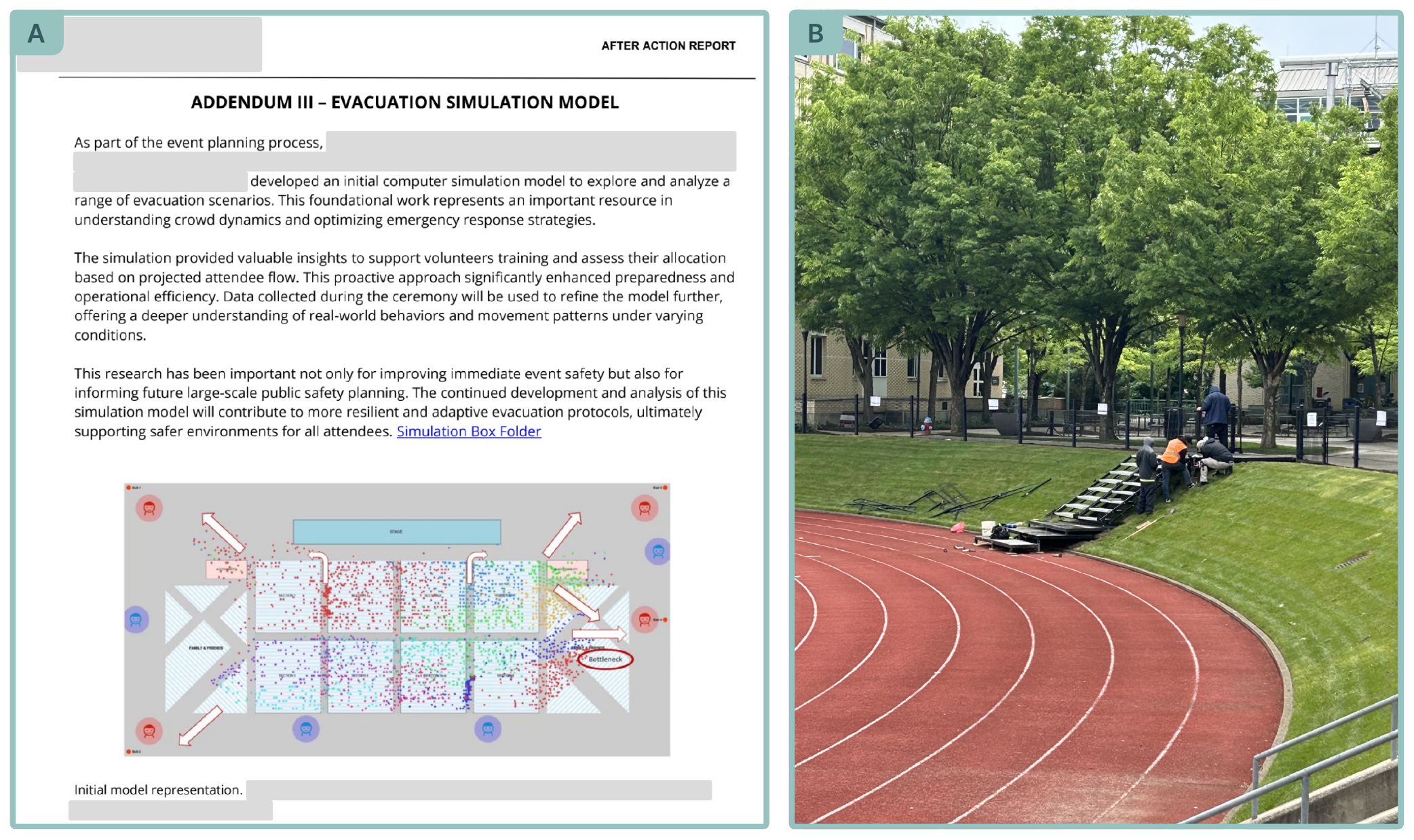}
    \caption{\rev{Preparedness documentation involving the simulation} and changes implemented for the 2026 commencement. \rev{(A)} The simulation was incorporated into the team's after-action documentation as one input to subsequent preparedness planning. \rev{(B)} By the 2026 commencement, the university had expanded evacuation capacity and added temporary accessible egress options\rev{, informed by several inputs including the simulation,} while longer-term stadium modifications were under consideration.}
    \Description{Two-panel figure documenting how the simulation entered the university's preparedness process and the resulting 2026 commencement arrangements. Panel A shows an excerpt from an institutional after-action report containing an addendum on the evacuation simulation model and an image of the simulated stadium, with identifying text redacted. Panel B shows a temporary ramp and egress structure installed beside the stadium track for the 2026 commencement. The figure connects the simulation's incorporation into institutional planning materials with the later expansion of evacuation and accessible egress capacity.}
    \label{fig:evidence}
\end{figure*}

The simulation also became connected to the team's preparedness practice.
\rev{Before the 2025 commencement, selected videos from V3} were incorporated into coordinator training, giving staff a concrete view of expected crowd movement and the role of coordinator placement during an evacuation.
\rev{Because the team had found some of the simulated movement unrealistic (Section~\ref{subsec:iterative_development}), \textit{P1} used several clips that left out those portions and added arrows and other icons to simulation screenshots, so that coordinators would not be misled.}
Later simulation results entered planning discussions about exit capacity, accessible evacuation, coordinator deployment, and communication under localized threats (\rev{Fig.~\ref{fig:timeline}}).
In particular, the simulations raised concerns that the existing egress capacity could be insufficient and that concentrating accessible evacuation on a small number of routes created additional risk.
The preparedness team brought these concerns to the broader commencement planning group\rev{. During the August 2025 working session, \textit{P1} also arranged an assessment by Homeland Security, which took place later that year. The planning group weighed the simulation's concerns together with event feedback (Fig.~\ref{fig:evidence}A), facilities constraints, and this external assessment, so we cannot isolate the simulation's contribution to the changes that followed.}
By the 2026 commencement, the university had expanded evacuation capacity and added accessible egress options\rev{, and} the team planned to retain these arrangements while longer-term stadium modifications were developed (Fig.~\ref{fig:evidence}\rev{B}).

Across these phases, each version provided the starting point for the next round of discussion and development.
Section~\ref{sec:findings} examines the recurring patterns in this process and what they tell us about how the contextual specification of a social simulation develops over time.
\section{Findings}
\label{sec:findings}

Our 28-month co-development speaks to a broader question: \textbf{How can we develop social simulations for wicked problems in policy practice when we do not know what to model in advance?}
The previous section traced how the simulation changed over time as practitioners and researchers worked through this problem in practice.
Drawing across those episodes, our qualitative analysis yielded four findings about why contextual specification remains incomplete, how relevant context becomes discoverable through simulation development, what kinds of context become consequential, and how LLM agents shape this process.

\subsection{Why can relevant context not be fully specified in advance?}
\label{subsec:conditional_context}

We found two reasons why a complete contextual specification was unavailable at the beginning of development.
First, whether a contextual detail mattered depended on the behavior, scenario, or intervention represented in the current simulation.
Second, the knowledge needed to recognize that relevance was distributed across people, institutional artifacts, and prior experience.
Practitioners often knew the facts that later entered the simulation; what developed over time was an understanding of which facts were consequential for the model.

\subsubsection{What matters depends on what the simulation already represents.}
Family relationships illustrate this distinction.
Our first commencement simulation represented friendship groups because earlier conversations had established that students might coordinate with people they knew.
Once participants saw friendship groups affect evacuation, the relevance of family relationships to the model became apparent.
\textit{P4} explained:

\begin{quote}
``For every student, there is potentially a minimum of two family members in attendance. If you're thinking about a friend group having a strong connection, you also have to consider the family connection. They are not with their family during commencement, so there is that question of: where are they, and do I go help them evacuate?''
\end{quote}

Family members had attended commencement every year, yet their presence alone had not made them part of the initial specification.
Once family relationships entered the model, their location in the stadium mattered because students might try to find them.
Representing those locations then made the arrangement of chairs and pathways consequential for movement.
The relevance of accessibility changed in a similar way across scenarios\rev{. During a tornado evacuation, a ramp on the planned route gave attendees who needed it an accessible exit. A localized threat on the same side of the stadium could make that ramp lead toward danger or prompt police to close it, leaving those attendees without an accessible route.}
What needed to be specified therefore depended on relationships among people, environments, and scenarios that became consequential in the current model.

We observed a similar pattern in emergency communication.
Participants had extensive experience with alert wording and audience response before our collaboration.
When those accounts were translated into simulated behavior, details such as whether people read an entire alert, how prior emergency training shaped interpretation, and how capitalization affected attention became relevant to the model.
These details were familiar parts of communication practice, but practitioners had little reason to enumerate them before seeing how the simulation handled a message.

\subsubsection{Relevant knowledge was distributed across people and records.}
Emergency preparedness, communications, police, student affairs, facilities, and event staff each knew different parts of how an incident or commencement would unfold.
\textit{P3} described this directly:
``Departments do different things. We don't always know what the other groups are working on.''

The same distribution appeared in the materials that entered the project.
Event layouts described the physical setting, predefined messages captured communication procedures, after-action reports recorded lessons from previous events, and practitioners drew on experiences that were never written into those documents.
Some knowledge also came from other universities and emergency-response organizations.
A complete specification would therefore have required knowing in advance which pieces of this distributed expertise would become consequential for a simulation whose behavior had yet to be seen.

Relevant context, in this sense, was not a fixed inventory of facts about commencement.
It was the subset of those facts that became consequential for a particular representation and use of the simulation.
This made the boundary of the model difficult to determine in advance and raised the question of how relevant context could become discoverable during simulation development.

\subsection{How can relevant context be discovered through simulation development?}
\label{subsec:progressive_contextualization}

\subsubsection{Partial simulations made missing context easier to see.}
Seeing agents move, communicate, or respond to an intervention allowed participants to compare the represented behavior with their experience and explain what would make the situation unfold differently.
These explanations supplied context for subsequent versions, whose changed behavior then opened further questions.
Looking back on the collaboration, \textit{P1} described much the same process:

\begin{quote}
``We provide you data, you come with the simulation, and then we go, `Oh, we didn't think about that.' Then we provide you more information, like, `Why don't you add family members?' You give us data again. It is really a loop of learning.''
\end{quote}

\subsubsection{Each revision changed what practitioners noticed next.}
Once seating geometry and exit constraints produced congestion, participants began asking where coordinators would encounter the crowd and whether instructions would reach people before bottlenecks formed.
Uneven exit use made the capacities and characteristics of individual exits more consequential.
Context discovery was therefore \textit{state-dependent}: what practitioners could recognize as relevant depended partly on what the simulation already represented and the behavior that representation produced.

\subsubsection{Disagreements showed where stronger grounding was needed.}
After we added family seating and other physical constraints, one version produced a movement pattern that practitioners considered implausible: attendees moved through seating areas much more often than practitioners expected.
Because the team had begun considering simulation video for coordinator training, the discrepancy mattered to how they might use the output.
Participants drew on previous commencements, where people relied more heavily on the stadium tracks and established pathways, and the mismatch led us to observe the 2025 commencement and record routine dispersal.
Comparing the event with the simulation focused attention on track use, exit choice, congregation, family regrouping, and dispersal time.
After these patterns were incorporated, practitioners recognized more of the movement they knew from the event and raised further details, including historical changes in transportation and the use of visual instructions alongside spoken announcements.
The discrepancy thus revealed both a weakness in the current representation and the evidence needed to revise it.

Scenario changes produced another dependency chain.
Once accessibility needs and accessible routes were represented, a localized threat made the location of those routes consequential.
Closing one side of the stadium changed which accessible exits remained usable and raised questions about how attendees would learn which directions were safe.
Those questions brought communication modalities, police authority, and incident command into the specification.
Participants also drew on after-action reports, previous emergencies, and experiences from other institutions when a simulated scenario reached beyond what they had directly observed at commencement.

Across these episodes, partial simulations served as concrete objects through which consequential context could become visible. 
Grounding became part of the same process when practitioners could not resolve a discrepancy from professional experience alone: mismatches identified assumptions that required stronger evidence before the simulation could support more consequential uses.

\subsection{What kinds of context become consequential through this process?}
\label{subsec:context_layers}

\subsubsection{Context extended beyond individual agents.}
The consequential context that emerged through this process took multiple forms. 
Rather than remaining limited to richer descriptions of individual agents, it included relationships among people, features of the physical environment, institutional procedures, and knowledge accumulated through previous events.
Contextualizing the simulation therefore required specifying both the people being simulated and the world in which their behavior took place.
Table~\ref{tab:context_layers} summarizes five forms of context that repeatedly became consequential during the co-development.

\begin{table*}[t]
\centering
\small
\caption{Forms of context that became consequential through the co-development. Their effects often depended on relationships across categories and on the scenario being examined.}
\begin{tabularx}{\textwidth}{
    >{\raggedright\arraybackslash}p{0.16\textwidth}
    >{\raggedright\arraybackslash}X
    >{\raggedright\arraybackslash}X
}
\toprule
\textbf{Context} &
\textbf{Examples from the co-development} &
\textbf{What it changed in the simulation} \\
\midrule

\textbf{Individual} &
Prior emergency knowledge, attention to messages, emotional response, mobility and accessibility needs &
How an attendee interpreted information, when they acted, and which actions were feasible for them \\
\addlinespace

\textbf{Relational} &
Friendships, family ties, group communication, regrouping plans, and landmarks &
Whether movement depended on finding, waiting for, or communicating with other people \\
\addlinespace

\textbf{Physical} &
Seating rows, tracks and paths, ramps, stairs, exit widths, crowd density, and event scale &
Which routes were available, how people could move through the venue, and where congestion formed \\
\addlinespace

\textbf{Institutional and operational} &
Coordinator roles, police authority, communication channels, announcement timing, and incident command &
Who could give instructions, which interventions were feasible, and how responsibilities changed across scenarios \\
\addlinespace

\textbf{Historical and experiential} &
Prior commencements, after-action reports, previous emergencies, and practices at other institutions &
Which simulated behaviors practitioners expected and where additional grounding was needed \\
\bottomrule
\end{tabularx}
\label{tab:context_layers}
\end{table*}

\subsubsection{Different kinds of context became consequential together.}
Accessibility, for example, could be represented as an individual mobility need, but its behavioral consequences depended on the physical environment.
A wheelchair user's route depended on where ramps were located, how congested they became, and whether a threat made one of them unsafe.
Family relationships similarly became consequential through spatial separation: graduates and their families were seated in different areas and might try to regroup before leaving.
Communication about regrouping then interacted with where families could physically meet.

Institutional context became more prominent when the team explored specific emergencies.
\rev{In the tornado scenario}, the simulation largely followed the event team's existing evacuation procedures.
A bomb threat could require police to close particular exits and communicate which directions remained safe, while an active-shooter scenario changed who held authority and what coordinators themselves should do.
The same attendee could therefore act differently under the same physical layout because the information, institutional response, and available routes had changed.

\subsubsection{Past events helped contextualization.}
Historical and experiential knowledge helped practitioners judge these relationships.
They compared simulated movement with previous commencements, drew lessons from emergencies elsewhere, and referred to after-action reports when reasoning about situations the university had not directly experienced.
These histories influenced what participants considered plausible and which assumptions they wanted grounded before an output entered training or planning.

Taken together, these findings make the scope of contextualization broader than agent specification.
A detailed persona still operates in an underspecified setting if the simulation omits the family member the person is trying to find, the ramp they can use, the announcement they receive, or the institutional decision that closes an exit.
Developing a contextualized social simulation therefore requires discovering not only relevant differences among agents, but also the social, physical, institutional, historical, and experiential context within which their behavior becomes consequential.

\subsection{What role do LLM agents play in enabling this development process?}
\label{subsec:llm_malleability}

\subsubsection{LLM agents made newly identified social context easier to model.}
Many conditions that practitioners introduced could be expressed semantically as a part of an agent's situation: a family relationship, knowledge about a threat, an emergency announcement, a coordinator's instruction, prior emergency experience, or an emotional state.
Once these conditions were articulated, later versions could incorporate them without requiring a separate behavioral rule for every possible combination.

This capacity mattered because participants were accustomed to exercises populated by generic actors.
One emergency preparedness specialist \rev{(\textit{P4})} described the people in conventional tabletop scenarios as a ``blank human'':

\begin{quote}
``When you normally do tabletops or exercises, it's a blank human. You don't know who they are. They're all going to act the same, and that's not true in real-life scenarios.''
\end{quote}

The participant connected this to differences within the university community.
A college student, a family member visiting from another country, and a K--12 student can approach an evacuation with different knowledge and expectations.
LLM agents gave the team a practical way to express some of these differences and examine how they might shape behavior within the same event.

This malleability made newly articulated context easier to incorporate across versions.
When participants explained that families would try to regroup, agents could be given family relationships and reason about where to meet.
When a scenario introduced a localized threat, the information available to agents could specify its direction.
When coordinators redirected attendees, that instruction could enter the agents' local context and affect subsequent decisions.
Later systems allowed several of these contextual conditions to be changed directly during scenario exploration, bringing contextual questions and simulated consequences into the same interaction.

\subsubsection{LLM agents did not replace explicit modeling.}
Some parts of contextualization still required explicit modeling outside the LLM.
Rows, paths, exit capacities, crowd density, timing, and hazard dynamics had to be represented in the simulated environment, and institutional processes needed enough structure for the right information and authority to reach the agents.
An agent could reason that an accessible route was preferable only if the simulation represented where that route was and whether it remained available.
LLM agents therefore supported contextualization of agent behavior while remaining dependent on explicit representations of the broader social, physical, and institutional setting.

\rev{In the commencement versions, the LLM chose among represented destinations such as exits and meeting points, decided whether to wait for or regroup with others, wrote group messages, and gave a rationale for each decision. A spatial engine moved agents along walkable paths and handled density, collisions, threat avoidance, and the routine movement revised after the 2025 observation (Appendix~\ref{app:implementation-v5}). Some behavior that practitioners reacted to therefore came from the movement model, including the frequent movement through seating areas described in Section~\ref{subsec:iterative_development}. The benefits we attribute specifically to LLM agents concern incorporating new semantic context and making agent decisions legible. Other executable simulations can also offer inspectability through execution and plausible crowd flow.}

\subsubsection{LLM agents made incomplete specifications behaviorally inspectable.}
Their generative capacity also shaped what practitioners could learn from incomplete versions.
LLM agents continued to make decisions and produce rationales when important local context was absent.
In the early communication system, agents appeared to process the full alert, which led practitioners to point out that recipients often scan messages and may respond differently to formatting choices.
In the commencement simulation, agents chose \rev{destinations} even when the stadium geometry and habitual movement patterns were still incomplete.
These outputs exposed assumptions that practitioners could question and supplied concrete cases through which consequential omissions became visible.

Coherent behavior under incomplete specifications also raised the standard for grounding when outputs were intended to support higher-stakes practice.
\rev{\textit{P5}} explained this requirement when discussing active-shooter scenarios:
\begin{quote}
``If I'm going to show information to them about something tied to an active shooter, it has to be rooted in things that are true.''
\end{quote}

This concern shaped how participants treated different versions.
Incomplete simulations could support exploration because questionable behavior gave the team something to investigate.
Training and operational planning required stronger evidence for the contextual assumptions on which the relevant behavior depended.
\rev{The same capacity to generate coherent behavior therefore} made continued grounding necessary as the simulation moved closer to training and operational use.
\section{Discussion}
\label{sec:discussion}

Our study asked how we might develop social simulations for wicked problems in policy practice when we do not fully know what to model in advance.
Our findings show that model specification can continue through simulation development: provisional simulations gave practitioners concrete behavior to inspect, and their responses revealed relationships, constraints, and evidence that subsequent versions needed to incorporate.
Importantly, what became relevant next depended partly on what the current simulation already represented (Fig. \ref{fig:teaser}).
In this section, we characterize this relationship between simulation execution and model specification as \emph{recursive modeling}, consider how LLM agents and simulation-development tools can support it, and examine how simulations developed through this process can contribute to longer-term institutional learning.

\subsection{Recursive Modeling: Simulation as Part of Model Specification}
\label{subsec:discussion_specification}

Social simulation requires modelers to \rev{specify} actors, mechanisms, interactions, and environmental conditions.
Conventional \rev{approaches} often \rev{establish these elements through} theory, empirical evidence, and domain knowledge \rev{before implementation}~\cite{gilbert2005simulation, bruch2015agent}.
\rev{Contextual specification can also} remain open during development.
\rev{We characterize this pattern of iterative model development as recursive modeling: executing provisional simulations reveals consequential omissions and dependencies that inform subsequent specifications; those revisions, in turn, shape which further contextual requirements become recognizable.}

\rev{Recursive modeling builds on participatory modeling, group model building, and iterative design, which already treat model construction as a process through which stakeholders and modelers learn about a system together~\cite{VOINOV2018232, vennix1999group, koh2018designing} and in which a model can play different roles as development unfolds~\cite{bolt2021analytical}. Technology probes~\cite{hutchinson2003technology} and Research through Design~\cite{10.1145/1240624.1240704} similarly show that provisional artifacts can surface knowledge that is difficult to articulate in advance.

Building on these traditions, our contribution focuses on how recursive modeling unfolded in the development of an LLM-agent social simulation for a wicked policy problem. 
In such problems, complex and interdependent social conditions make it difficult to determine which contextual details are consequential in advance, even with knowledgeable practitioners. 
LLM agents can generate behavior without requiring every behavioral mechanism to be explicitly specified, making the identification and grounding of consequential context an important part of development. 
This flexibility supports recursive modeling through early exploration of incomplete specifications, in which simulated behavior can reveal contextual requirements that had not emerged during prior participatory engagement.}

Inspecting simulated behavior made consequential actors, relationships, physical conditions, and institutional processes visible as additional requirements for the underlying representation.
This process led to progressive contextualization rather than simple accumulation of detail.
Adding family relationships, for example, made seating location consequential; representing seating and movement then made paths, accessibility, and coordinator interventions consequential.
\rev{Although practitioners were familiar with family relationships and accessibility needs, neither had emerged as a modeling concern during four earlier sessions. Upon examining V2, which showed students coordinating with friends and moving with homogeneous mobility, did practitioners recognize these conditions as relevant to the model.
What practitioners could recognize as missing thus depended on what the current simulation already represented, a more specific pattern than the general expectation that models improve with stakeholder feedback.}

Recursive modeling also linked specification with empirical grounding.
When simulated movement through seating areas conflicted with practitioners' expectations, the discrepancy identified routine crowd movement as something that required direct observation.
Observing the actual commencement then supplied evidence about path use, exit choice, congregation, and dispersal that informed subsequent versions.
Grounding was therefore not always a separate validation stage after model construction; discrepancies encountered during development could reveal which assumptions needed to be checked against observations, records, or prior experience.

Keeping specification open, however, raises the question of when a simulation contains enough context.
This is especially important for wicked problems, where a fully articulated model may remain out of reach.
Our data suggest that contextual adequacy depends on the intended use of a simulation output.
Early versions could support useful exploration despite substantial omissions because their purpose was to provoke questions and expose assumptions.
When the team considered using simulation video for coordinator training, implausible movement became consequential because staff could learn an incorrect pattern from it.
Active-shooter scenarios prompted stronger demands for historical and operational evidence.
Recursive modeling can therefore support movement toward a provisionally adequate specification for a particular use.
A practical criterion is whether unresolved assumptions could materially change the inference, training message, or action that the output is meant to support.

\subsection{Designing Contextualized Social Simulations with LLM Agents}
\label{subsec:discussion_design}

Simulation development tools typically foreground the model that currently exists.
However, recursive modeling points to a need to also preserve how that model came to exist.
During development, practitioners and modelers need to know what context has been represented, where it came from, which scenarios it applies to, and how strongly it has been grounded.

The history of why these elements entered the model is equally useful.
When a practitioner observes people moving through an area they would usually avoid and explains that attendees normally use the track because rows constrain movement, that explanation connects an observed behavior to a missing contextual condition.
A development environment could preserve this connection alongside the subsequent model change and the evidence used to ground it.
Over time, this would create a record of dependencies within the specification: family relationships led to family seating, seating introduced path constraints, and those constraints exposed a movement discrepancy that prompted observation of the real event.
Such provenance would help developers understand what may need reconsideration when a simulation is moved to another venue, population, or scenario.

This also suggests a more targeted approach to grounding.
Developers rarely have data for every aspect of a complex social setting, especially in rare-event domains.
A development environment could help practitioners identify which simulated behaviors matter for the current use and attach appropriate evidence to the contextual assumptions behind them, whether that evidence comes from direct observation, institutional records, after-action reports, or professional experience.
The goal is to make the evidentiary status of consequential parts of the model visible as its specification develops.

LLM agents support recursive modeling because many newly articulated contextual conditions can be expressed semantically and incorporated without constructing a new behavioral mechanism for every case~\cite{park2022social, park2023generative}. \rev{Broadly trained foundation models may carry an implicit, if incomplete, representation of many possibly relevant variables}~\cite{bommasani2022}.
Other forms of context still required explicit modeling: routes, exit capacities, density, hazard dynamics, and organizational processes needed structured representations that determined what actions were physically or institutionally possible.
LLM agents therefore provide a malleable behavioral substrate for recursive modeling rather than eliminating the need to construct the broader simulated world.

The same generative capability that makes LLM agents useful during recursive modeling also creates a grounding challenge.
LLM agents continue to make decisions when important context is absent, which means provisional simulations can remain behaviorally productive even while their specifications are incomplete.
This can be useful during exploration because the resulting behavior gives practitioners something concrete to question. 
However, it can also make underspecified simulations appear more complete than they are~\cite{kapania2025simulacrum, zhou2024real}.
Development tools should therefore make the current contextual boundary visible and help users trace agent behavior back to the contextual conditions and evidence represented when that behavior was generated.

\subsection{Institutional Learning for Wicked Problems in Policy Practice}
\label{subsec:discussion_learning}

These findings matter not only for how contextualized social simulations are developed, but also for how they can become part of ongoing policy practice.
Wicked problems in policy practice require institutions to make consequential decisions despite incomplete knowledge, changing conditions, and limited opportunities to learn from direct experience~\cite{rittel1973dilemmas, marchau2019decision, march1991learning}.
Emergency preparedness illustrates this challenge particularly clearly.
In our case, the team planned events, conducted exercises, reviewed what happened, drew lessons from incidents elsewhere, and revised procedures through after-action processes.
Yet serious emergencies provide few opportunities for direct experiential learning because the events that plans are designed for may be rare or never occur locally~\cite{march1991learning}.
Participants described tabletop exercises as a way to find weaknesses in a plan before it has to operate under real conditions.

Contextualized social simulation can create additional occasions for this kind of learning.
A provisional simulation gives practitioners a concrete scenario to inspect between real incidents and can bring knowledge from different organizational roles, previous events, and external cases into the same representation.
This helps explain why participants saw the simulation as useful preparation for tabletop exercises.
Their tabletop sessions are short and depend on specialists from several units being available at the same time.
Using simulation beforehand can help identify which scenarios, assumptions, and coordination questions deserve attention when those specialists come together.

For wicked problems in policy practice, this points to a role for simulation beyond producing forecasts of what will happen.
Simulation can create synthetic occasions for examining the plan and for discovering weaknesses in the model through which that plan is being examined.
In our study, this learning eventually entered the team's existing preparedness process.
Simulation videos were used in coordinator training, and simulation results \rev{were one of several inputs to} discussions of evacuation capacity and accessibility.
Those results were considered alongside event feedback, professional experience, facilities constraints, and an external safety assessment before changes were implemented for the 2026 commencement.
Policy-facing simulations may therefore be most useful when they become part of established processes of evidence gathering, review, and revision, with their assumptions and evidentiary limits made visible within those processes.

\subsection{Limitations and Future Work}
\label{subsec:discussion_limitations}

Our account comes from one sustained collaboration with a university emergency preparedness team.
Commencement offered several conditions that supported the development process we observed: it recurred annually, the physical setting was relatively stable, routine behavior could be observed directly, and we had sustained access to domain professionals over multiple development cycles.
Other wicked policy problems may provide fewer opportunities for observation, involve settings that change more rapidly, or allow only episodic engagement with practitioners.
We therefore do not know what degree of sustained interaction or environmental stability is needed to support recursive modeling, or whether the same state-dependent discovery process would emerge under shorter or less continuous engagements.
\rev{Within these limits, recursive modeling may be most relevant where consequential context is interdependent, an early executable model can be shown to people who know the setting, some routine behavior is observable, and engagement spans several development cycles, as in other large public events, venue emergencies, or shelter operations. It may matter less when the main difficulty lies in specifying behavioral mechanisms for settings whose relevant context is already well understood.}
Future work should examine what forms and durations of engagement are sufficient for using provisional simulations to discover consequential context in other policy domains.

We observed routine commencement behavior instead of a real emergency evacuation.
Our evidence therefore supports claims about simulation development and use, not claims that the final simulation accurately predicts behavior during an actual emergency.
It does not establish predictive validity for behavior during an active shooter, bomb threat, or other rare emergency.
Further work is needed to understand how routine observations, exercises, historical incidents, after-action reports, expert knowledge, and other evidence can be combined to ground different components of simulations when the behavior of greatest interest cannot be observed directly.

The contextual specification in this study was shaped primarily by professionals responsible for preparedness and communication.
Students, family members, people with disabilities, volunteers, and other people represented in the simulation did not participate to the same extent in deciding how they should be modeled.
If simulation development helps determine what becomes part of the model, participation also affects which contextual dependencies are likely to become visible.
Our resulting specification may therefore reflect the perspectives and operational concerns of institutional professionals more strongly than the lived experiences of the populations represented.
\rev{This limitation bears directly on our accessibility findings. Accessibility entered the model through practitioners' knowledge and venue materials as mobility differences, accessible seating, and accessible routes, leaving out the range of disabilities among attendees, assistance from companions, accessible communication, and attendees' own evacuation preferences. People with disabilities would likely identify dependencies that our specification missed.}
Future work should study how people represented in the simulation can directly contest these assumptions and how model development proceeds when stakeholder groups disagree about what matters.

We identified recursive modeling retrospectively through qualitative analysis of one co-development trajectory rather than prospectively testing it as a predefined development logic.
The sequence of contextual dependencies in our case was shaped by the simulation's evolving state, the scenarios practitioners chose to explore, and the people involved in the collaboration. 
To assess how broadly this development logic applies, future work should examine recursive modeling prospectively across multiple projects, identify conditions under which it is useful or unnecessary, and evaluate practices for preserving provenance, grounding assumptions, and structuring stakeholder review.

Finally, we did not compare this co-development process with conventional agent-based models (ABMs) or other simulation architectures.
Our findings show that LLM-agent malleability supported recursive modeling in this case, especially by shortening the path from articulating newly relevant contextual conditions to inspecting some of their behavioral consequences.
\rev{However, we have not established whether this development logic applies to other simulation architectures or whether}  LLM-agent simulations support it more effectively than other modeling approaches. 
Conventional ABMs, interactive simulation environments, or hybrid architectures may support similar specification-through-simulation processes through different representational mechanisms.
Comparative work could examine how modeling architectures differ in the effort required to express, revise, inspect, and ground newly discovered context.

\section{Conclusion}

This study examined how social simulations for policy practice can be developed when what matters to model is not fully known in advance, drawing on a 28-month collaboration with university emergency preparedness professionals.
Our findings show that simulation itself can become part of model specification: provisional simulations make assumptions and behaviors concrete, giving practitioners a basis for discovering which parts of the setting the model needs to represent and where stronger grounding is needed.
In our study, this development process progressively revealed consequential context, as successive simulations brought into view relationships, physical conditions, institutional processes, and historical knowledge whose relevance had been difficult to establish beforehand.
LLM agents supported this process by making newly articulated contextual conditions easier to enact, while their ability to generate coherent behavior under incomplete specifications increased the need for continued grounding.
Simulation outputs became part of preparedness training and planning and were considered alongside other evidence in decisions about evacuation capacity and accessibility.
Contextualized social simulations can support policy practice not only by representing possible futures, but also by helping organizations learn what their models need to represent.

\bibliographystyle{ACM-Reference-Format}
\bibliography{references}

\appendix

\setcounter{table}{0}
\setcounter{figure}{0}
\renewcommand{\thetable}{App.\arabic{table}}
\renewcommand{\thefigure}{App.\arabic{figure}}

\section{\texorpdfstring{\rev{Engagement Record}}{Engagement Record}}
\label{app:record}

\rev{Table~\ref{tab:sessions} lists the ten sessions that formed the core of the interactional record, with the participants who attended and the simulation version discussed in each. Each of these sessions was recorded and transcribed. Two earlier meetings in 2024, held to set up the collaboration, were not recorded and appear as open circles in Fig.~\ref{fig:timeline}. Table~\ref{tab:quotes} identifies the session from which each participant quote in the paper is drawn. Table~\ref{tab:emails} gives the dates of the twelve substantive email exchanges, which discussed model assumptions, contextual details, requested revisions, and follow-up questions. Emails that only arranged logistics, such as scheduling, were not included in the corpus.}

\begin{table}[h]
\centering
\small
\caption{Recorded interviews and working sessions.}
\label{tab:sessions}
\begin{tabularx}{\columnwidth}{@{}l Y l Y@{}}
\toprule
\textbf{Date} & \textbf{Session type} & \textbf{Participants} & \textbf{Simulation discussed} \\
\midrule
Sep. 16, 2024 & Formative interview & P1, P2, P3 & None \\
Oct. 21, 2024 & Working session & P1, P2, P3 & V1 \\
Nov. 21, 2024 & Formative interview & P1 & None \\
Dec. 9, 2024 & Formative interview & P3 & None \\
\addlinespace
Apr. 4, 2025 & Working session & P1, P4, P5 & V2 \\
Apr. 18, 2025 & Working session & P1, P4, P5 & V3 (early version) \\
Jun. 26, 2025 & Working session & P1, P4, P5 & V4 \\
Aug. 12, 2025 & Working session & P1, P4, P5 & V4 scenario runs \\
\addlinespace
Mar. 19, 2026 & Working session & P1, P4, P5 & V5 \\
May 26, 2026 & Follow-up interview & P1, P4, P5 & V5 \\
\bottomrule
\end{tabularx}
\end{table}

\begin{table}[h]
\centering
\small
\setlength{\tabcolsep}{4pt}
\caption{Source sessions of the participant quotes in the paper.}
\label{tab:quotes}
\begin{tabularx}{\columnwidth}{@{}Y c c l@{}}
\toprule
\textbf{Quote (opening words)} & \textbf{Sec.} & \textbf{Part.} & \textbf{Session} \\
\midrule
``People don't read\ldots'' & \ref{subsec:initial_simulation} & P3 & Oct. 21, 2024 \\
``Did you think about people with disabilities\ldots'' & \ref{subsec:initial_simulation} & P5 & Apr. 4, 2025 \\
``By the time some of these folks\ldots'' & \ref{subsec:iterative_development} & P5 & Apr. 18, 2025 \\
``This is very much what we saw\ldots'' & \ref{subsec:iterative_development} & P1 & Jun. 26, 2025 \\
``I think the tool is really good for the prep work\ldots'' & \ref{subsec:final_simulation} & P5 & May 26, 2026 \\
\addlinespace
``For every student, there is potentially\ldots'' & \ref{subsec:conditional_context} & P4 & Apr. 4, 2025 \\
``Departments do different things\ldots'' & \ref{subsec:conditional_context} & P3 & Dec. 9, 2024 \\
``We provide you data, you come with the simulation\ldots'' & \ref{subsec:progressive_contextualization} & P1 & Aug. 12, 2025 \\
``When you normally do tabletops or exercises\ldots'' & \ref{subsec:llm_malleability} & P4 & Aug. 12, 2025 \\
``If I'm going to show information to them\ldots'' & \ref{subsec:llm_malleability} & P5 & May 26, 2026 \\
\bottomrule
\end{tabularx}
\end{table}

\begin{table}[h]
\centering
\small
\caption{Dates of substantive email exchanges.}
\label{tab:emails}
\begin{tabularx}{\columnwidth}{@{}l Y@{}}
\toprule
\textbf{Year} & \textbf{Dates} \\
\midrule
2025 & Jan. 27, Mar. 14, Apr. 8, Apr. 29, May 2, May 9, May 12, Aug. 27, Sep. 26 \\
2026 & Feb. 26, May 18, Aug. 8 \\
\bottomrule
\end{tabularx}
\end{table}

\section{Qualitative Analysis Codebook}
\label{app:codebook}

The interactional record, including session transcripts, substantive email exchanges, and relevant field notes, was the primary material for qualitative coding. We examined simulation versions, maps, plans, and other institutional materials alongside these coded episodes to establish what information was available at different points in the collaboration and how the simulation changed over time.

\rev{The first author} began with open codes that stayed close to particular episodes in the co-development. Through review and discussion with two other researchers, these codes were consolidated into the codebook reported below. Codes were allowed to co-occur within the same excerpt when an episode involved several analytic processes. During thematic analysis, we examined both recurring codes and their relationships across successive simulation versions.

For readability, we organize the codebook below into four families that correspond to the questions used to present our Findings. This organization was introduced during later analytic synthesis. The four questions in Section~\ref{sec:findings} were developed after the initial coding rather than used as coding categories at the outset.

\subsection{Why relevant context was difficult to specify}

These codes captured why contextual requirements remained open during development, including changes in what became relevant, knowledge that surfaced through interaction with a representation, and differences in what participants or organizational units knew.

\begin{table*}[t]
\centering
\small
\caption{Codes concerning why relevant context could not be fully specified in advance.}
\begin{tabularx}{\textwidth}{
    >{\raggedright\arraybackslash}p{0.15\textwidth}
    >{\raggedright\arraybackslash}X
    >{\raggedright\arraybackslash}p{0.22\textwidth}
    >{\raggedright\arraybackslash}p{0.23\textwidth}
}
\toprule
\textbf{Code} &
\textbf{Definition / when applied} &
\textbf{Boundary} &
\textbf{Example from the data} \\
\midrule

\textbf{R1 Conditional relevance} &
A contextual detail becomes important because of a particular scenario, behavior, intervention, or outcome represented in the simulation. &
Excluded general statements that context matters without identifying what made the detail consequential. &
The availability of a particular exit becomes consequential when a localized threat closes routes on one side of the stadium. \\
\addlinespace

\textbf{R2 Tacit relevance} &
A practitioner knows a domain fact but articulates its importance for the model after encountering a concrete representation or simulated behavior. &
Excluded factual information that was newly learned by the practitioner during the study. &
Practitioners raised family regrouping, accessibility, and seating rows after seeing versions that omitted these conditions. \\
\addlinespace

\textbf{R3 Distributed context ownership} &
Knowledge needed for the model is distributed across organizational roles, teams, documents, or units. &
Excluded differences among simulated agents that did not concern organizational knowledge. &
Communications staff, police, event organizers, and emergency preparedness staff held different parts of the information needed to specify an emergency scenario. \\
\addlinespace

\textbf{R4 Evolving problem/use} &
The intended purpose or use of the simulation changes and alters which contextual details become consequential. &
Excluded technical refinement that did not change the intended use or question being examined. &
The project moved through message testing, evacuation exploration, coordinator training, and process-improvement discussions. \\

\bottomrule
\end{tabularx}
\label{tab:codebook_relevance}
\end{table*}

\subsection{How relevant context became visible}

These codes captured interactions through which practitioners and researchers identified missing assumptions, dependencies, and needs for additional evidence while reviewing or modifying the simulation.

\begin{table*}[t]
\centering
\small
\caption{Codes concerning how relevant context became discoverable during simulation development.}
\begin{tabularx}{\textwidth}{
    >{\raggedright\arraybackslash}p{0.15\textwidth}
    >{\raggedright\arraybackslash}X
    >{\raggedright\arraybackslash}p{0.22\textwidth}
    >{\raggedright\arraybackslash}p{0.23\textwidth}
}
\toprule
\textbf{Code} &
\textbf{Definition / when applied} &
\textbf{Boundary} &
\textbf{Example from the data} \\
\midrule

\textbf{D1 Breakdown elicitation} &
A surprising, incorrect, or implausible simulation output prompts a practitioner to explain expected behavior or identify a missing assumption. &
Excluded suggestions that were unrelated to an observed simulation output. &
Practitioners questioned excessive movement through seating areas and explained that attendees usually relied more heavily on stadium tracks. \\
\addlinespace

\textbf{D2 Representational prompting} &
Seeing a concrete simulation prompts someone to identify a missing contextual factor even when the current behavior is not clearly incorrect. &
Excluded contextual information supplied before a relevant representation was shown. &
Seeing friendship groups in the commencement simulation prompted practitioners to raise family relationships and regrouping behavior. \\
\addlinespace

\textbf{D3 Counterfactual probing} &
Changing a scenario or intervention exposes a new dependency or contextual requirement. &
Excluded reruns performed only for technical debugging. &
Moving coordinators, closing exits, and changing the threat from severe weather to a localized bomb threat raised different planning questions. \\
\addlinespace

\textbf{D4 Grounding comparison} &
A simulation is compared with observation, a historical event, an after-action report, an existing procedure, or another evidence source. &
Excluded plausibility judgments that did not refer to an external experience or record. &
Routine simulated movement was compared with recordings of commencement and practitioners' experience of previous events. \\
\addlinespace

\textbf{D5 Context cascade} &
Representing one contextual condition makes another condition newly relevant to the model. &
Excluded independent additions that did not arise from a dependency in the current representation. &
Adding family relationships made family location relevant; representing family seating then made rows, pathways, and their effects on movement consequential. \\

\bottomrule
\end{tabularx}
\label{tab:codebook_discovery}
\end{table*}

\subsection{What kinds of context became consequential}

These codes described the contextual conditions that practitioners connected to simulated behavior. They are coding-level distinctions and are somewhat more granular than the five forms summarized in Table~\ref{tab:context_layers}. In particular, we retained temporal and communication context as a separate code during analysis because timing, modality, and message sequence appeared repeatedly across episodes. In the Findings, these conditions are discussed with the institutional and operational arrangements through which communication occurred.

\begin{table*}[t]
\centering
\small
\caption{Codes describing forms of context that became consequential during the co-development.}
\begin{tabularx}{\textwidth}{
    >{\raggedright\arraybackslash}p{0.15\textwidth}
    >{\raggedright\arraybackslash}X
    >{\raggedright\arraybackslash}p{0.22\textwidth}
    >{\raggedright\arraybackslash}p{0.23\textwidth}
}
\toprule
\textbf{Code} &
\textbf{Definition / when applied} &
\textbf{Boundary} &
\textbf{Example from the data} \\
\midrule

\textbf{C1 Interpretive/behavioral context} &
Individual characteristics or states that affect perception, attention, motivation, emotion, interpretation, or mobility. &
Excluded social relationships and environmental constraints. &
Prior emergency training, cultural expectations, attention to an alert, calm or panic, and individual accessibility needs. \\
\addlinespace

\textbf{C2 Relational context} &
Behavior depends on a social relationship, group membership, or obligation to another person. &
Excluded co-location without a social relationship. &
Friend groups, family ties, parent--child relationships, group communication, and plans to regroup. \\
\addlinespace

\textbf{C3 Spatial/affordance context} &
The physical arrangement of a setting changes what actors can perceive or do, or how easily an action can be carried out. &
Excluded general descriptions of a scenario that did not constrain action. &
Ramps, stairs, seating rows, tracks, bleachers, exits, and pathway geometry. \\
\addlinespace

\textbf{C4 Institutional/procedural context} &
Organizational roles, authority, procedures, resources, or intervention boundaries shape what actions are available. &
Excluded individual preferences or informal social relationships. &
Police authority, coordinator responsibilities, incident command, approval processes, and emergency-response procedures. \\
\addlinespace

\textbf{C5 Temporal/communication context} &
The timing, sequence, modality, wording, or availability of information changes how a person can respond. &
Excluded stable characteristics of an individual agent. &
Phased announcements, text and visual information, message length, response timing, and changes in instructions during an evacuation. \\
\addlinespace

\textbf{C6 Historical/epistemic context} &
Past events, records, or professional experience provide evidence for judging what is plausible, consequential, or sufficiently grounded. &
Excluded general domain knowledge without reference to a prior event, record, or experience. &
Previous commencements, after-action reports, prior emergencies, and experiences shared from other institutions. \\

\bottomrule
\end{tabularx}
\label{tab:codebook_context}
\end{table*}

\subsection{How LLM agents shaped the development process}

These codes captured properties of the LLM-agent simulation that affected how contextual conditions could be represented, revised, and inspected during the co-development.

\begin{table*}[t]
\centering
\small
\caption{Codes concerning the role of LLM agents and simulation outputs in the development process.}
\begin{tabularx}{\textwidth}{
    >{\raggedright\arraybackslash}p{0.15\textwidth}
    >{\raggedright\arraybackslash}X
    >{\raggedright\arraybackslash}p{0.22\textwidth}
    >{\raggedright\arraybackslash}p{0.23\textwidth}
}
\toprule
\textbf{Code} &
\textbf{Definition / when applied} &
\textbf{Boundary} &
\textbf{Example from the data} \\
\midrule

\textbf{L1 Semantic malleability} &
A social or semantic condition can be added or recombined through natural-language representations and used to change agent behavior across simulation versions. &
Excluded ordinary parameter changes that did not depend on LLM interpretation of contextual information. &
Family roles, threat information, personas, and coordinator instructions could be incorporated into agents' local contexts. \\
\addlinespace

\textbf{L2 Generative completion} &
An LLM agent produces behavior under an incomplete specification and thereby fills gaps that have not been explicitly modeled. &
Excluded behavior determined by an explicitly represented rule or environmental constraint. &
\rev{Agents waited for or went to find family members even when no regrouping plan or meeting point had been specified in the model.} \\
\addlinespace

\textbf{L3 Behavioral legibility} &
An LLM-generated rationale or dialogue makes the relationship between represented context and an agent's action available for inspection. &
Excluded aggregate outcomes for which no agent-level reasoning was available. &
Agent interviews and group-chat traces were used to examine why agents selected particular exits or waited for other people. \\
\addlinespace

\textbf{L4 Developmental embedding} &
Simulation outputs enter preparation, reflection, training, or planning activities during development. &
Excluded use of the simulation as an automated operational decision maker. &
Recorded simulation video entered coordinator training, and simulation runs informed later tabletop preparation and planning discussions. \\

\bottomrule
\end{tabularx}
\label{tab:codebook_llm}
\end{table*}

\subsection{From codes to themes}

Our final findings were developed by examining relationships among codes across the longitudinal record. For example, family relationships first appeared when a concrete simulation prompted practitioners to identify an omitted social obligation (\textbf{D2}, \textbf{R2}, \textbf{C2}). Adding families made their locations and seating arrangement consequential, creating a sequence of dependent contextual additions (\textbf{D5}, \textbf{C3}). A later movement pattern conflicted with practitioners' experience (\textbf{D1}) and led us to compare the simulation with prior events and direct observation of commencement (\textbf{D4}, \textbf{C6}). Similar sequences appeared when accessibility, threat location, exit availability, communication, and institutional authority became connected across later scenarios.

We developed \emph{recursive modeling} during thematic synthesis as a higher-level interpretation of these recurring sequences across simulation versions. The concept captures how behavior generated from one provisional specification could expose consequential omissions or dependencies, after which a revised specification created new conditions for what practitioners could notice and question. The four analytic questions in the Findings organize different parts of this process while drawing on overlapping codes from the tables above.

\section{Technical implementation across simulation versions}
\label{app:simulation-implementation}

This appendix describes the implementation of the five major simulation versions summarized in the development process. We give concise descriptions of V1--V4 and a fuller account of V5, which was the version used for later scenario exploration. The descriptions focus on what was computationally represented in each version and on the implementation changes that affected the behavior practitioners reviewed.

\subsection{V1: Emergency-message interpretation and propagation}
\label{app:implementation-v1}

V1 was a non-spatial LLM-agent simulation focused on emergency communication. Student agents were initialized with generated personas containing characteristics that could affect how they interpreted institutional messages, such as attention, prior experience, stress, and susceptibility to misinterpretation. Given an announcement, the LLM generated each agent's interpretation and likely reaction, and a separate assessment step estimated the extent of misinterpretation. A second component modeled information propagation over multiple rounds. Agents incorporated received information into their local context and chose whether to remain idle, share information, or evacuate; agents that shared information generated new messages that could become inputs to other agents in later rounds. The resulting simulation represented differences in message interpretation and social information flow, without an explicit physical environment for the emergency.

\begin{figure*}[t]
    \centering
    \includegraphics[width=0.45\linewidth]{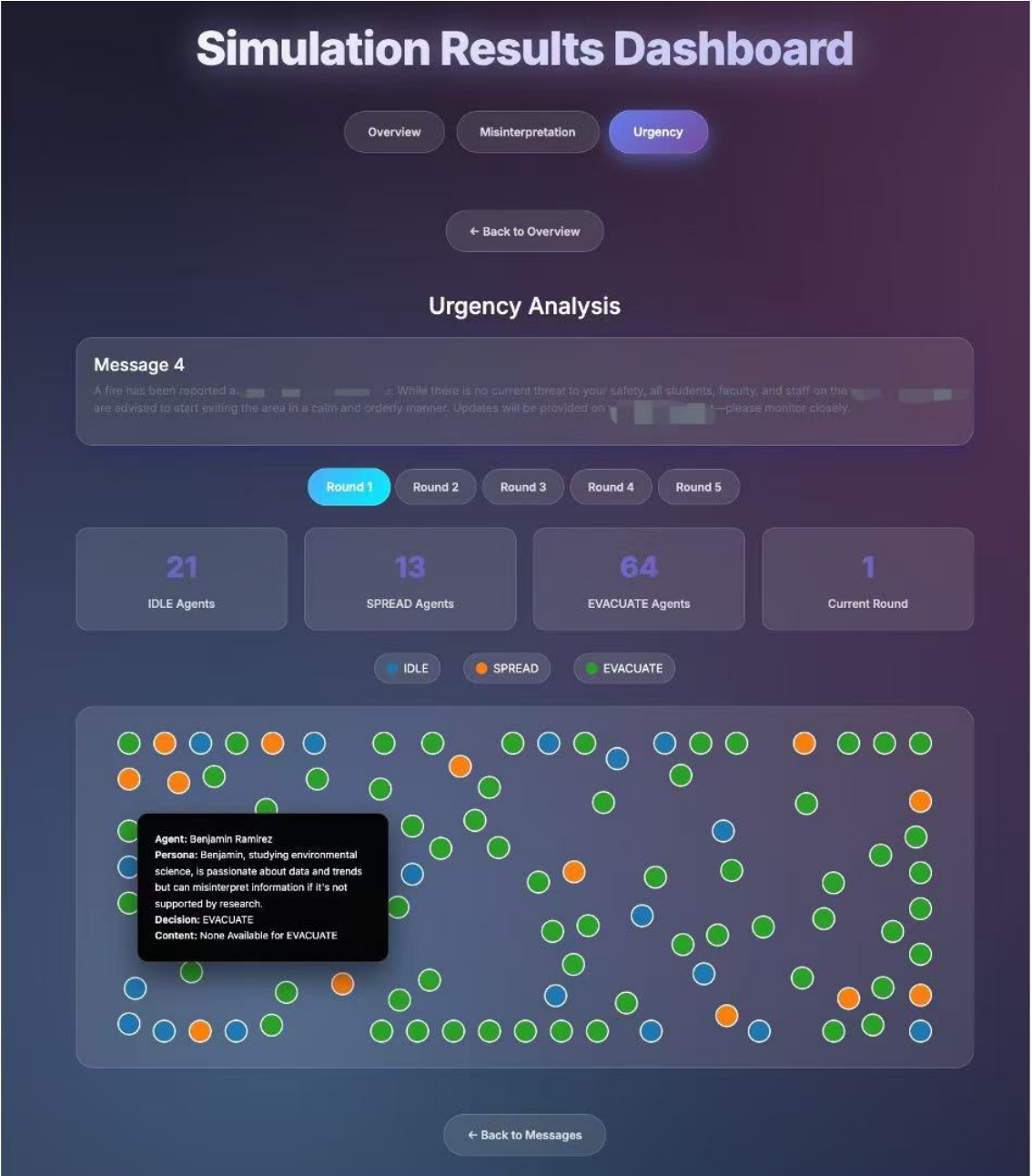}
    \caption{V1 modeled persona-conditioned student responses to emergency messages and the subsequent propagation of information among agents.}
    \Description{Screenshot of the V1 Simulation Results Dashboard in the Urgency Analysis view. The interface displays an emergency message, controls for five simulation rounds, and summary counts for the current round: 21 idle agents, 13 agents spreading information, and 64 evacuating agents. Below, colored circular markers represent individual agents, with blue indicating idle, orange indicating spread, and green indicating evacuate. Hovering over an agent opens a tooltip showing the agent's persona, decision, and contextual information.}
    \label{fig:implementation-v1}
\end{figure*}

\subsection{V2: Initial commencement simulation}
\label{app:implementation-v2}

As summarized in Table~\ref{tab:iterations}, V2 changed the modeled setting from online emergency communication to the university commencement. The simulation placed approximately 500 student agents in a coarse rectangular environment divided into four regions. Agents belonged to friendship groups, received an evacuation announcement, and selected where to move in response. This version introduced a spatial representation and made social relationships visible together with evacuation behavior, while the venue itself remained abstract and the simulated population was much smaller than the actual event.

\begin{figure*}[t]
    \centering
    \includegraphics[width=0.45\linewidth]{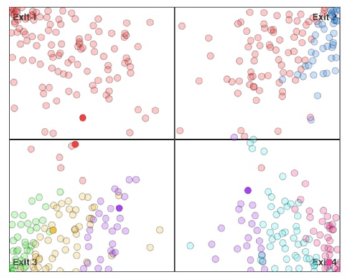}
    \caption{V2 modeled approximately 500 students, friendship groups, a coarse four-region commencement space, and an evacuation announcement.}
    \Description{Screenshot of the V2 commencement simulation. Approximately 500 student agents are represented as colored circular markers moving within a simplified rectangular environment divided into four regions. Colors indicate students' majors, while exits are positioned around the perimeter of the space. The view shows the agents' spatial distribution and movement during an evacuation scenario in the initial coarse representation of the commencement setting.}
    \label{fig:implementation-v2}
\end{figure*}

\subsection{V3: Expanded social and physical context}
\label{app:implementation-v3}

V3 expanded the population to approximately 3,000 agents and added the contextual conditions identified through review of V2, as summarized in Table~\ref{tab:iterations}. The model incorporated family relationships, accessibility needs, a more detailed representation of the commencement venue, seating constraints, exits, and event coordinators, together with the university's evacuation announcement. These additions connected agents' social decisions to their positions in the venue: students could account for family members located elsewhere, accessible routes depended on the represented environment, and coordinator placement could affect the information available to nearby attendees. The more detailed geometry also made differences among exits and movement through seating areas visible in the simulation.

\begin{figure*}[t]
    \centering
    \includegraphics[width=0.45\linewidth]{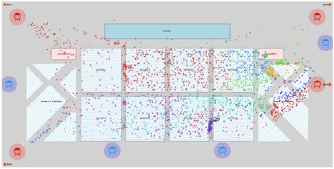}
    \caption{V3 modeled approximately 3,000 attendees with family ties, accessibility needs, seating constraints, exits, and event coordinators.}
    \Description{Screenshot of the V3 commencement simulation in a more detailed representation of the stadium. Thousands of attendee agents are shown as colored points distributed across student seating, family seating, surrounding pathways, and bleacher areas. Multiple exits are marked around the perimeter, including accessible routes, and event coordinators are positioned at several locations within and around the venue. The view shows how the expanded social and physical context shaped crowd distribution and evacuation movement.}
    \label{fig:implementation-v3}
\end{figure*}

\subsection{V4: Event-scale population and grounded routine movement}
\label{app:implementation-v4}

V4 scaled the commencement simulation to approximately 13,000 attendees and revised its routine movement using observations from the 2025 commencement, as summarized in Table~\ref{tab:iterations}. The stadium representation retained the social and accessibility context developed in V3 while incorporating observed patterns of track and pathway use, exit choice, congregation, family regrouping, and dispersal. These revisions provided the movement baseline used in later emergency scenarios. With the larger population and revised movement model in place, the simulation could also represent localized threat locations and route availability, which made directional information, communication conditions, accessible evacuation, and institutional response roles more consequential.

\begin{figure*}[t]
    \centering
    \includegraphics[width=0.45\linewidth]{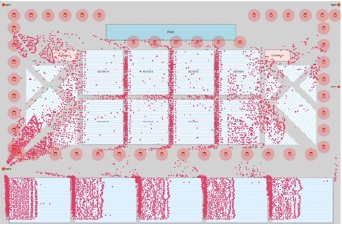}
    \caption{V4 scaled the simulation to approximately 13,000 attendees and revised routine movement using observations of the 2025 commencement.}
    \Description{Screenshot of the V4 commencement simulation at approximately the scale of the full event. Thousands of attendee agents are shown as red points distributed across student seating, family seating, bleachers, tracks, and surrounding pathways within the stadium. Numerous exits are marked around the venue perimeter, and the crowd distribution reflects the more detailed event geometry and routine movement patterns incorporated after observation of the 2025 commencement.}
    \label{fig:implementation-v4}
\end{figure*}

\subsection{V5: Final scenario-exploration system}
\label{app:implementation-v5}

V5 retained the event-scale population, stadium representation, social relationships, accessibility conditions, and movement baseline developed in the previous versions. It added a runtime for changing scenario conditions and comparing their effects without reconstructing the simulation for each planning question. The final implementation used a React frontend and a Python backend built with FastAPI, asynchronous I/O, and SQLite. The live simulation combined LLM-based agent decisions with an explicit spatial engine that advanced movement and environmental state. The final commencement instantiation contained 12{,}278 attendee agents, reported as approximately 13,000 in the main text.

\begin{figure*}[t]
    \centering
    \includegraphics[width=0.95\linewidth]{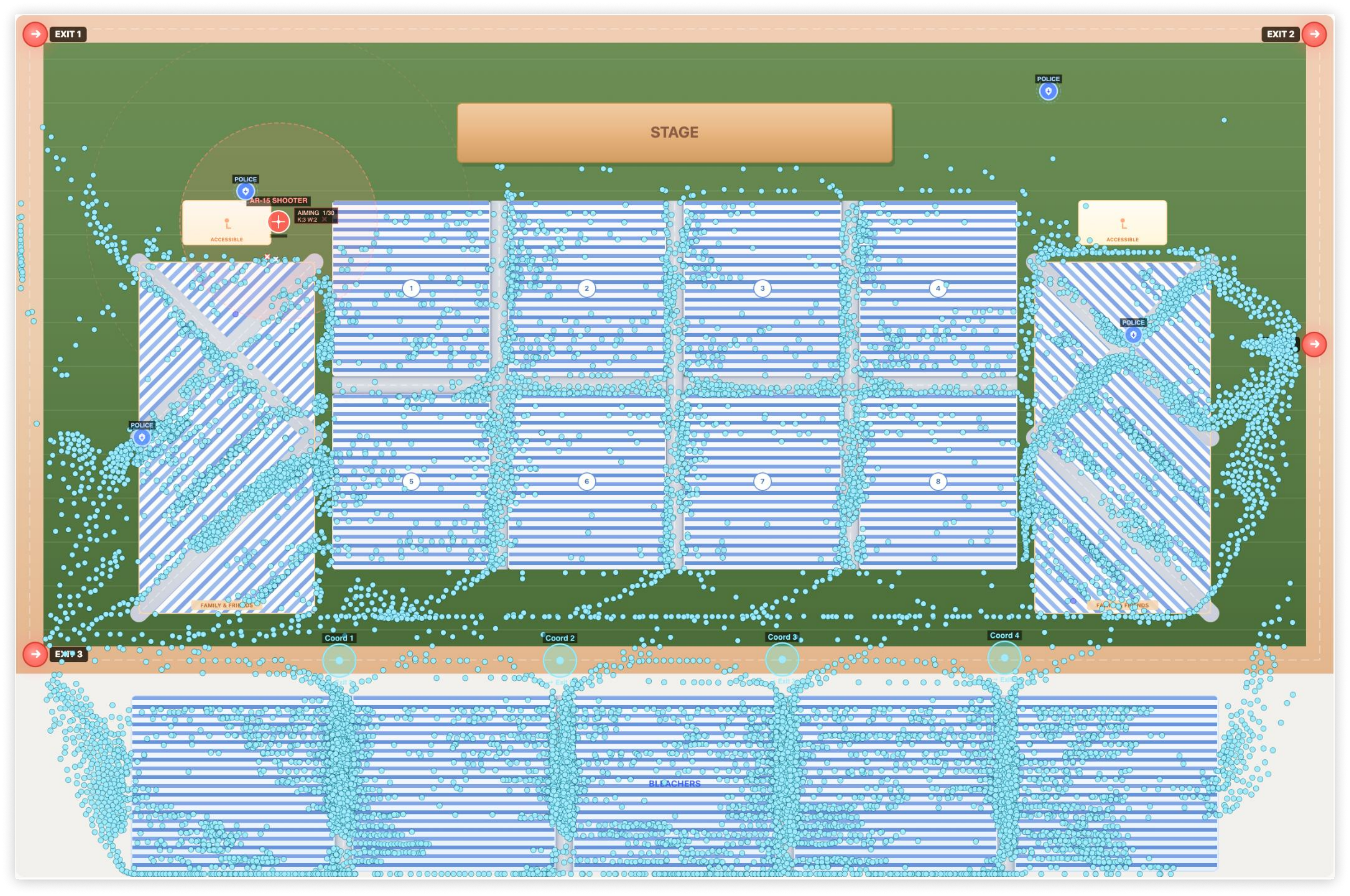}
    \caption{V5 retained the event-scale commencement model while allowing practitioners to vary announcements, coordinators, exits, obstacles, and threat locations across emergency scenarios.}
    \Description{Screenshot of the V5 commencement simulation during an active-shooter scenario. The interface shows the full stadium layout with student seating blocks, family seating areas, bleachers, stage, pathways, accessible areas, and exits. Thousands of attendee agents are represented as light-blue points distributed throughout the venue and along evacuation routes. Police and coordinator positions are marked in the environment, while the active-shooter threat is shown near the upper-left seating area with an associated range indicator. The view illustrates the final system's combined representation of crowd movement, social and accessibility context, institutional actors, and scenario-specific threats.}
    \label{fig:implementation-v5}
\end{figure*}

Each attendee agent had a pre-generated persona, a social-group membership, a location, and mobility information used by the simulation. Co-attending agents could belong to friendship or family groups, which allowed movement decisions to depend on regrouping and communication with other people. Agents did not invoke the LLM during every simulation round. An agent entered deliberation when its relevant context changed, for example after receiving a new announcement, encountering a coordinator directive, or becoming exposed to a nearby threat. The backend then constructed a bounded local context containing the agent's persona, recent social interaction, nearby people and threats, and reachable destinations. Deliberation requests were batched and processed asynchronously using \texttt{gpt-4.1-nano}. The model returned a destination choice, a short rationale, and, when applicable, a message for the agent's social group. Returned destinations were matched to destinations represented by the simulation before they were passed to the movement system.

Social groups could coordinate around intermediate destinations rather than immediately selecting an exit. The runtime tracked the destination selected by each group and whether its members had arrived. Agents waiting at a meeting location could resume deliberation once the relevant group members arrived, which allowed behaviors such as regrouping before evacuation to unfold over several rounds. Group discussions used bounded histories and a limited deliberation budget so that group coordination did not require an unbounded sequence of LLM calls.

The spatial engine operated on a walkability representation of the commencement venue containing seating areas, tracks and paths, exits, obstacles, and accessible routes. Navigation used precomputed flow fields toward exits and other destinations. At each movement step, the engine combined this global route guidance with motion toward the agent's current target, local repulsion from nearby agents, and avoidance of represented threats. Collision handling kept agents within walkable regions, while movement speed could change with local density, mobility settings, injury state, and coordinator influence. The routine movement assumptions carried forward from V4 were revised using the 2025 commencement observation, including observed reliance on established tracks and pathways and patterns of exit use and dispersal.

V5 exposed scenario conditions as mutable simulation state. Practitioners could change announcement text, coordinator locations and directives, exit availability, obstacles, and threat locations. Each intervention updated the relevant part of the environment and, when necessary, rebuilt navigation information or the local context supplied to affected agents. Agents whose information or circumstances had changed returned to deliberation, while agents with unchanged context continued under their existing movement plans. This mechanism allowed the same population and venue to be used for \rev{tornado}, localized bomb-threat, and active-shooter scenarios while changing the information, routes, and institutional conditions relevant to each case. \rev{The same mechanism can also represent other hazards, such as fire, lightning, and chemical leaks, which were not explored with participants during this study.}

The backend saved simulation state after each round, including agent positions and states, destinations, decisions, group messages, and active environmental conditions. It also retained the runtime information needed to resume a saved state. Practitioners could therefore inspect earlier points in a run, continue from saved states, and compare runs that shared an initial configuration but differed in later interventions. The interface paired the crowd-level spatial view with agent-level decisions and rationales so that practitioners could inspect both movement patterns and the decisions that contributed to them.

The empirical grounding of these components differed across the final model. Routine commencement movement was compared with direct observation of the 2025 event and revised using observed path use, congregation, exit choice, regrouping, and dispersal. Representations of emergency procedures and communication drew on institutional materials and the preparedness team's professional knowledge, while rare emergency scenarios also drew on prior incidents and other historical evidence discussed during the collaboration. We did not observe an actual emergency evacuation during the study, so the implementation of bomb-threat and active-shooter behavior was used for scenario exploration rather than treated as a validated prediction of behavior during such an event.

\end{document}